\documentclass[conference]{IEEEtran}
\IEEEoverridecommandlockouts
\usepackage{cite}
\usepackage{amsmath,amssymb}
\usepackage{graphicx}
\usepackage{booktabs}
\usepackage{float}
\usepackage{placeins}
\usepackage{multirow}
\usepackage{xcolor}
\usepackage{url}
\usepackage{xspace}
\usepackage{pifont}
\usepackage{algorithm}
\usepackage{algorithmic}
\usepackage[hidelinks]{hyperref}
\graphicspath{{figures/}}
\newcommand{\Oz}{\texttt{-Oz}\xspace}
\newcommand{\Os}{\texttt{-Os}\xspace}
\newcommand{\Othree}{\texttt{-O3}\xspace}
\newcommand{\cmark}{\ding{51}}
\newcommand{\xmark}{\ding{55}}

\begin{document}
\title{Clew: Using Predicted Flag Effects to Reduce Code~Size}
\author{\IEEEauthorblockN{Reza Sajjadinasab\IEEEauthorrefmark{1}\IEEEauthorrefmark{3},
Xiteng Yao\IEEEauthorrefmark{1},
Sanjay Arora\IEEEauthorrefmark{2},
Ulrich Drepper\IEEEauthorrefmark{2},
and Martin Herbordt\IEEEauthorrefmark{1}\IEEEauthorrefmark{3}}
\IEEEauthorblockA{\IEEEauthorrefmark{1}ECE Department, Boston University\quad
\IEEEauthorrefmark{2}Red Hat Inc.\quad
\IEEEauthorrefmark{3}\{sajjadi, herbordt\}@bu.edu}}
\maketitle

\begin{abstract}
Compiled code is replicated on every machine that executes it, so each byte removed reduces the storage and transfer costs of every copy.
To reduce code size, GCC provides \Oz{}, which applies the same optimization flags to all programs.
A separate selection of flags for each program can reduce code size further.
Autotuning performs this selection by search, but searching typically requires tens to hundreds of builds.
Learned selectors avoid these builds.
Trained on other programs, they adopt the highest-ranked flag configuration, but a prediction error can determine which configuration ranks first.
We find that individual flag changes from \Oz{} have nearly additive effects on code size, so Clew, the flag selector we present, can decide on each flag independently and make just those changes predicted to reduce code size.
Without any prior builds, Clew produces code 1.03\% smaller than \Oz{} on the first build (geometric mean over 91 C programs).
In contrast, all ten learned selectors we evaluate produce larger code than \Oz{} on average across the same programs.
The code and benchmark are available at \url{https://github.com/RS9977/Clew}.

\end{abstract}


\section{Introduction}\label{sec:intro}
Every machine that executes a program, from datacenter server to phone, requires its own copy of the compiled code, so the cost of each additional byte recurs in every copy~\cite{N1,Chabbi}.
High-performance computing (HPC) sites, for example, install the same software stacks from prebuilt binaries on many machines~\cite{N6}.
To reduce code size, developers can use \Oz{}, a GCC optimization level that targets small code~\cite{N4}, but \Oz{} applies one fixed selection of optimization flags to every program.

A program-specific selection of flags can yield smaller code than a fixed optimization level~\cite{A12}.
A configuration specifies which flags are enabled and which are disabled.
Because the best configuration varies across programs~\cite{N7}, autotuning conducts a new search for each program, typically building and measuring tens to hundreds of configurations~\cite{A5,N8}.

Developers who do not autotune typically build only once, so those who seek smaller code than with \Oz{} must select a better configuration before this build.
A learned cost model could inform this selection, because it predicts the code size of a configuration without building it~\cite{B1}.
Trained once on other programs, such a model can generalize to unseen programs~\cite{D2}.

Learned selectors, likewise trained on other programs, can select configurations before the first build.
They generally do so by adopting what we call the top pick, the whole configuration they estimate to be best.
Among these selectors, learned rankers identify the top pick by scoring configurations with a cost model~\cite{B7}.
Other selectors reuse configurations that proved most effective on similar training programs~\cite{B9}, or select from a coreset, a small fixed set that covers many programs~\cite{B3}.
Adopting the top pick invites the optimizer's curse~\cite{D7}, because the highest of several noisy estimates is on average an overestimate of the selected configuration's quality.
The top pick is also sensitive to a single prediction error, which can alter the entire configuration.

Per-flag selection never ranks whole configurations.
Instead, it starts from an optimization level and retains or changes each flag according to that flag's own measured effect~\cite{A10,A11,A12}.
However, measuring each effect requires at least one build.
Can the predictions of a learned cost model replace these measurements and select flags that yield smaller code than \Oz{} before the first build of an unseen program?

On average, they can.
This is possible because code size is nearly additive in flag changes.
When several flags are changed together from \Oz{}, we find that their combined effect is close to the sum of their individual effects (Section~\ref{sec:additivity}).
The single choice among whole configurations therefore becomes a separate choice for each flag, determined only by the sign of that flag's predicted effect.
An error in a predicted effect then matters only if it reverses the sign, and only for that flag.

We present Clew, which selects a first configuration and assembles a short candidate list before any build (Fig.~\ref{fig:overview}).
For the first configuration, Clew starts from \Oz{} and applies a simple sign rule that changes a flag exactly when its predicted effect is negative, so each change should reduce code size.
The predicted effects are obtained from cost models trained once, on other programs.
Any single cost model can misjudge a flag, so Clew averages the effects over a model ensemble~\cite{R4}.
Clew then averages the result with a per-flag prior, one effect per flag shared by all programs, because averaging can partly cancel each estimate's error.
For developers who can afford more builds, the same cost models also guide a search for the rest of the candidate list.

Over 91 C programs, code from Clew's first build is 1.03\% smaller than with \Oz{} in geometric mean, whereas the first choices of all ten learned selectors we evaluate increase code size on average (Table~\ref{tab:selectors}).
Random search and autotuners require more builds than Clew for the same size reduction (Section~\ref{sec:results}).
Without retraining, Clew also reduces first-build code size on average across held-out HPC packages, which are scientific libraries and applications with their own build systems.

We make three contributions.
\begin{itemize}\setlength{\itemsep}{0pt}
\item \textbf{Near-additivity of code size.} We show on measured configurations that flag changes have nearly additive effects within a program, so flags can be selected without ranking configurations (Sections~\ref{sec:additivity}, \ref{sec:signrule} and~\ref{sec:why}).
\item \textbf{Clew.} We present a flag selector that obtains flag effects from cost models instead of from builds of the program (Section~\ref{sec:method}).
\item \textbf{A benchmark of 91 C programs.} We construct a benchmark with 2,000 configurations per program and check the output of every build (Section~\ref{sec:setup}).
\end{itemize}

\section{Background and Problem}\label{sec:background}
Each of the 115 GCC optimization flags that we tune is either on or off, which corresponds to a space of $2^{115}$ configurations.
A configuration is represented by a vector $\mathbf{x}\in\{0,1\}^{n}$, where $n$ is the number of tuned flags and $x_j=1$ indicates that flag $j$ is changed from its \Oz{} state, i.e., the state it has under \Oz{}.
The zero vector $\mathbf{x}=\mathbf{0}$ is thus \Oz{} itself.
To build a program $p$ with $\mathbf{x}$, we compile and link it and then perform an output check, which compares the output of the program with the reference output obtained under \Oz{}.
The result of the build is the code size $s_p(\mathbf{x})$, defined as the number of bytes in the executable sections of the binary.
The size ratio $r_p$ normalizes this code size to that of \Oz{}, and its logarithm is the log ratio $y_p$,
\begin{equation}
r_p(\mathbf{x}) \;=\; \frac{s_p(\mathbf{x})}{s_p(\mathbf{0})},
\qquad
y_p(\mathbf{x}) \;=\; \log r_p(\mathbf{x}),
\qquad \mathbf{x}\in\{0,1\}^{n}.
\label{eq:ratio}
\end{equation}
A negative log ratio corresponds to a reduction in code size relative to \Oz{}.
The logarithm converts products of relative size changes into sums, which allows us to evaluate whether flag effects are additive (Section~\ref{sec:additivity}).

A flag selector receives the source code of an unseen program $p$ and a build budget $B$, and returns a candidate list $L_p=(\mathbf{x}^{(1)},\dots,\mathbf{x}^{(B)})$ that is constructed before any build of $p$.
The first configuration, $\mathbf{x}^{(1)}$, determines the first build.
With additional builds, the developer evaluates the candidate list in its order and, after $b\le B$ builds, selects the smallest code that passed the output check, or \Oz{} if no such code is smaller than that of \Oz{}.
A build that fails the output check is treated as \Oz{}.
These rules define the checked ratio $\tilde r_p$ of an individual build and the list result $R_p(b)$ after $b$ builds,
\begin{equation}
\begin{aligned}
\tilde r_p(\mathbf{x}) &=
\begin{cases}
 r_p(\mathbf{x}) & \text{if its build passes,}\\
 1 & \text{otherwise,}
\end{cases}\\[2pt]
R_p(b) &= \min\Bigl\{1,\ \min_{i\le b} \tilde r_p\bigl(\mathbf{x}^{(i)}\bigr)\Bigr\}.
\end{aligned}
\label{eq:problem}
\end{equation}
The selector has two objectives, both to be minimized, namely the checked ratio of the first build and the list result.
With a list, the developer can fall back to \Oz{}, whereas a first build that passes the output check is scored at its own code size, even if this size is larger than that of \Oz{}.

For the first objective, a straightforward approach is to rank configurations by a cost model, where the prediction $\hat f_p(\mathbf{x})$ estimates the log ratio of $\mathbf{x}$ without a build.
The first configuration under this approach is the top pick $\hat{\mathbf{x}}_p$, the configuration with the lowest prediction in a finite set $S$.
The selection of the top pick is subject to the optimizer's curse~\cite{D7}.
Even if the prediction error of each configuration has a mean of zero, selecting the minimum favors configurations whose errors are negative by chance, so the true log ratio of the top pick is on average equal to or higher than its prediction,
\begin{equation}
\hat{\mathbf{x}}_p \;=\; \operatorname*{arg\,min}_{\mathbf{x}\in S}\, \hat f_p(\mathbf{x}),
\qquad
\mathbb{E}\bigl[\, y_p(\hat{\mathbf{x}}_p) - \hat f_p(\hat{\mathbf{x}}_p) \,\bigr] \;\ge\; 0.
\label{eq:toppick}
\end{equation}

\section{Method}\label{sec:method}
\begin{figure*}[t]
\centering
\includegraphics[width=\textwidth]{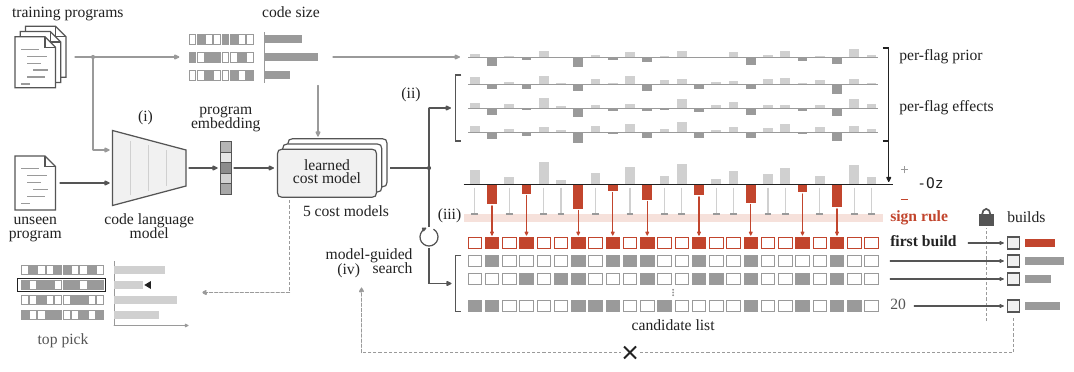}
\caption{\textbf{Clew selects the entire candidate list before the first build.} Clew embeds the unseen program (i) and estimates each flag's effect with its cost models (ii). The sign rule selects the first configuration (iii). Search fills the remaining slots (iv).}
\label{fig:overview}
\end{figure*}

Clew is trained once, offline, and then applied to each unseen program (Fig.~\ref{fig:overview}).
The offline stage trains five cost models and fits the per-flag prior on labeled configurations of other programs, where a label is a property of a configuration measured at compile time, such as object-file code size.
After establishing in Section~\ref{sec:additivity} why one effect per flag is sufficient, we describe in Section~\ref{sec:effects} how Clew (i) embeds an unseen program with a code language model and (ii) estimates the effect of each flag with the cost models.
Clew then (iii) selects the first configuration by applying the sign rule to the average of these effects and the prior (Section~\ref{sec:signrule}), and (iv) selects the remaining configurations of the list by two searches guided by a cost model (Section~\ref{sec:search}).

\subsection{Near-Additivity of Code Size}\label{sec:additivity}
Selecting flags by separately estimated effects is most reliable when the effects are nearly additive.
We therefore first evaluate how much of the variation in code size within a program is explained by one effect per flag.
The additive model expresses the log ratio as the sum of one effect $\beta_{p,j}$ for each changed flag and a residual $\varepsilon_p(\mathbf{x})$, which contains the interactions between flags,
\begin{equation}
y_p(\mathbf{x}) \;=\; \sum_{j=1}^{n} \beta_{p,j}\, x_j \;+\; \varepsilon_p(\mathbf{x}).
\label{eq:additive}
\end{equation}
For comparison, a pairwise model adds one term for each of the 6,555 flag pairs, which allows us to estimate the additional variation explained by pair interactions.

\begin{figure}[t]
\centering
\includegraphics[width=\columnwidth]{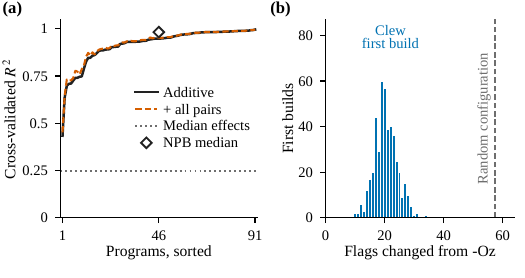}
\caption{\textbf{Code size is nearly additive within a program.} (a) Cross-validated $R^2$ of each program, sorted (median 0.948). Adding all pairwise terms increases the median to 0.953. The dotted line shows the result of using other programs' median effects and the diamond the NPB median. (b) The first configuration changes relatively few flags from \Oz.}
\label{fig:additivity}
\end{figure}

For each of the 91 benchmark programs separately, we fit both models by ridge regression to up to 2,000 configurations of the program that we built, measured and checked (Section~\ref{sec:shared}).
Each model is evaluated by its $R^2$ under 5-fold cross-validation, computed on configurations held out from the fit.
One effect per flag explains almost all of the variation in log ratio, with a median cross-validated $R^2$ of 0.948 (Fig.~\ref{fig:additivity}(a)).
Adding all pairwise terms increases this median only to 0.953.

Although the additive form is common to the programs, the values of the effects are program-specific.
When the effects of a program are replaced by the median effects of the other benchmark programs, the $R^2$ is only 0.25.
The effects must therefore be obtained for each program, and measuring them on the program itself requires a large number of builds~\cite{A10,A11,A12}.

\subsection{Per-Flag Effects from a Cost Model}\label{sec:effects}
\textbf{Program embedding.}
Following WarmTuner~\cite{B8}, we represent the program with a code language model instead of hand-written features.
Qwen2.5-Coder-1.5B~\cite{R3}, with its weights frozen, maps the LLVM intermediate representation (IR) that Clang generates from the source code at \texttt{-O0} to the program embedding $\mathbf{e}_p$, a vector of fixed length.
One component of $\mathbf{e}_p$ is the final hidden state of this model, pooled over the functions of all translation units to cover the entire program.
The other components of $\mathbf{e}_p$ are the outputs of two adapters that we train (Table~\ref{tab:a6-repro}).

\textbf{Cost model.}
Each cost model $f_m$ maps the program embedding and a configuration $\mathbf{x}$ to $\hat y_{p,m}(\mathbf{x})$, a prediction of the log ratio $y_p(\mathbf{x})$,
\begin{equation}
f_m \colon (\mathbf{e}_p, \mathbf{x}) \;\mapsto\; \hat y_{p,m}(\mathbf{x}) \approx y_p(\mathbf{x}),
\qquad m = 1, \dots, 5.
\label{eq:costmodel}
\end{equation}
The model consists of an attention network (the trunk) and ten output heads that predict properties measured at compile time, such as code size, compile time and instruction count (layer sizes in Table~\ref{tab:a6-repro}).
All heads are trained on the labels with a weighted objective, and Clew uses the predictions of the code-size head.

Used directly as $\hat f_p$ in Equation~\eqref{eq:toppick}, such a model would select a top pick.
A separate decision on each flag, however, needs one effect per flag instead of one prediction per configuration.
Because the effect of a flag in $f_m$ can depend on the other flags, we define the per-flag effect of flag $j$ as the predicted change in log code size from changing this flag, averaged over changes of the other flags~\cite{A10,A11}.
No measured code sizes are available for an unseen program, so we obtain the effects by fitting the additive model of Equation~\eqref{eq:additive} to the predictions of $f_m$.
To average over the other flags while separating the individual effects, we fit on a sample $S_p$ of 2,000 configurations in which each flag is changed from \Oz{} with probability 0.5, independently of the others.
The coefficients $\hat{\mathbf{a}}_m\in\mathbb{R}^n$ of this ridge regression without an intercept approximate the per-flag effects,
\begin{equation}
\hat{\mathbf{a}}_m \;=\; \operatorname*{arg\,min}_{\mathbf{a}\in\mathbb{R}^{n}}
 \sum_{\mathbf{x}\in S_p} \bigl( f_m(\mathbf{e}_p,\mathbf{x}) - \mathbf{a}^{\top}\mathbf{x} \bigr)^{2}
 + \lambda \lVert \mathbf{a} \rVert_2^{2},
\quad \lambda = 1.
\label{eq:effects}
\end{equation}

\subsection{The Sign Rule}\label{sec:signrule}
Because a single cost model may misjudge the effect of a flag, Clew averages the estimates of multiple cost models.
Each model is trained with a different random seed and a different bootstrap resample of the training programs.
One of the five cost models, $f_k$, is reserved as the search model, which guides the searches of Section~\ref{sec:search}.
The other four, $M_k$, form the model ensemble~\cite{R4}, and the average of their effects is
\begin{equation}
\bar{\mathbf{a}} \;=\; \frac{1}{|M_k|} \sum_{m\in M_k} \hat{\mathbf{a}}_m,
\qquad M_k = \{1,\dots,5\}\setminus\{k\}.
\label{eq:ensemble}
\end{equation}
While $\bar{\mathbf{a}}$ is specific to the program, the per-flag prior $\mathbf{w}\in\mathbb{R}^n$ is shared by all programs and is estimated by a hierarchical model fitted to all labeled programs (Appendix~\ref{sec:app-setup}).
Averaging the two can offset part of the error of each (Section~\ref{sec:res-signrule}) and yields the combined effects
\begin{equation}
\tilde{\mathbf{a}} \;=\; \tfrac{1}{2}\bigl(\bar{\mathbf{a}} + \mathbf{w}\bigr).
\label{eq:combined}
\end{equation}

The sign rule selects the first configuration by changing flag $j$ if and only if $\tilde a_j<0$.
In the additive model, the predicted log ratio $\tilde{\mathbf{a}}^{\top}\mathbf{x}$ is lowest when exactly the flags with a negative effect are changed, so the sign rule returns the exact minimum of this model over all configurations in $\{0,1\}^n$.
The top pick of Equation~\eqref{eq:toppick}, shown in gray in Fig.~\ref{fig:overview}, instead minimizes $\hat f_p$ and is selected only among the configurations in the set $S$,
\begin{equation}
\begin{aligned}
\hat{\mathbf{x}}_p &= \operatorname*{arg\,min}_{\mathbf{x}\in S}\ \hat f_p(\mathbf{x}) \qquad \text{(top pick)},\\
\mathbf{x}^{(1)}_p &= \underbrace{\operatorname*{arg\,min}_{\mathbf{x}\in\{0,1\}^{n}}}_{\text{all configurations}}\ \underbrace{\tilde{\mathbf{a}}^{\top}\mathbf{x}}_{\text{additive model}},\\
x^{(1)}_{p,j} &= \mathbf{1}\bigl[\tilde a_j < 0\bigr], \qquad j = 1,\dots,n,
\end{aligned}
\label{eq:signrule}
\end{equation}
where $\mathbf{1}[\cdot]$ is the indicator function.
The closest previous rule, Batch Elimination, makes the same decision based on the sign of an effect~\cite{A10}, but it measures the effects with builds, whereas Clew predicts them.

On average, the sign rule changes about 20 flags.
The first configuration is therefore close to \Oz{}, while a configuration of $S_p$ changes about half of all flags (Fig.~\ref{fig:additivity}(b)).

\subsection{Model-Guided Candidate List}\label{sec:search}
As is common in tensor compilers~\cite{D1,D2}, Clew's cost models propose the entire list, and the developer selects the configuration to keep based on the measured code sizes, which corrects inaccurate predictions.
Of the 20 slots in the candidate list, slot 1 contains the first configuration, slot 2 the best result of an independent search, and the remaining 18 slots the 18 best results of a model-guided search, with the results of both searches ranked by the search model $f_k$ (Algorithm~\ref{alg:clew}).

\begin{algorithm}[t]
\caption{Clew for one unseen program $p$ with search model $f_k$}
\label{alg:clew}
\begin{algorithmic}[1]
\REQUIRE code of $p$, models $f_1,\dots,f_5$, prior $\mathbf{w}$, budget \mbox{$B=20$}
\STATE $\mathbf{e}_p \gets$ embedding of $p$ \COMMENT{frozen model, adapters}
\STATE $S_p \gets$ 2,000 configurations, each flag changed with prob.~0.5
\FOR{$m \in M_k$}
  \STATE $\hat{\mathbf{a}}_m \gets$ ridge fit of $f_m(\mathbf{e}_p,\cdot)$ on $S_p$ \COMMENT{(\ref{eq:effects})}
\ENDFOR
\STATE $\tilde{\mathbf{a}} \gets \tfrac12\bigl(\tfrac{1}{4}\sum_{m\in M_k}\hat{\mathbf{a}}_m + \mathbf{w}\bigr)$ \COMMENT{(\ref{eq:ensemble}), (\ref{eq:combined})}
\STATE $x^{(1)}_j \gets \mathbf{1}[\tilde a_j < 0]$ for $j=1,\dots,n$ \COMMENT{(\ref{eq:signrule})}
\STATE $E_1 \gets$ end points of the independent search with $f_k$
\STATE $E_2 \gets$ end points of the model-guided search with $f_k$
\STATE $L_p \gets (\mathbf{x}^{(1)}$, best of $E_1$, 18 best of $E_2)$ by $f_k$
\RETURN $L_p$ \COMMENT{fixed before any build}
\end{algorithmic}
\end{algorithm}

A greedy search starts from one configuration, changes one flag at a time and terminates at a final configuration, its end point.
Both the independent and the model-guided search run multiple greedy searches in parallel, and they differ in how a change is scored.
At each step, the gradient of $f_k$ provides an estimate of the effect of every single-flag change on predicted code size, where lower is better.
In the independent search, each greedy search uses its own estimate as the score, whereas the model-guided search pools the estimates of all greedy searches still running and scores a change by their mean plus one standard deviation.
Because the gradient is only an estimate, the lowest-scoring changes are then evaluated with $f_k$ itself and scored again in the same way, individually or pooled, and the change with the lowest resulting score is applied.

To keep the search within the range on which the cost models were trained, we restrict the number of changed flags to between 51 and 64, the 10th and 90th percentiles in the training configurations.
The additional settings are provided in Table~\ref{tab:a6-repro} and Appendix~\ref{sec:app-setup}.

\phantomsection\label{sec:static}%
The candidate list is fixed and uses no build feedback.
In sequential model-based optimization, such as SMAC3~\cite{A7} and BOCA~\cite{A2}, build feedback means that a model is refitted after each build to the sizes measured so far and then selects the next configuration.
Clew omits this step, as indicated by the crossed dashed line in Fig.~\ref{fig:overview}.

\section{Experimental Setup}\label{sec:setup}
\textbf{Programs.}\phantomsection\label{sec:shared}
Unless stated otherwise, we use GCC 14 on x86-64 with the 115 tuned flags (Table~\ref{tab:a1-benchmark}).
The cost models are trained on 1,094 open-source programs, each a single C source file with labels for 39 configurations.
For testing, we construct a separate benchmark of 91 C programs from the LLVM test-suite, cBench and MiBench~\cite{S2a,S2b,S2c}.
The training set was collected from other sources, although five benchmark programs are related to it, and one of the five, bzip2, shares most of its code with a later version in the training set.
For each benchmark program, we build the 2,000 configurations $S_p$ of Section~\ref{sec:effects}, measure their sizes and check their outputs.
Clew selects configurations from its own predictions and never from the measured sizes.
Random search and six of the learned selectors select their configurations from this sample.

\phantomsection\label{sec:main}%
We define the cost of a method as the number of builds of the program.
The first build is reported at zero builds, because selecting its configuration requires none.
Results at 10 and 20 builds include the first build and correspond to the list result of Equation~\eqref{eq:problem}.
We report the size reduction over \Oz{} as $100\,(1-G)$ percent, where $G$ is the geometric mean of the per-program size ratios.
In addition to this mean, we report the worst-case increase, defined as the largest code-size increase of any program.
Clew is evaluated in five runs, in which each cost model is the search model once, and the reported values are means over the runs, with 95\% bootstrap intervals over programs~\cite{S1b}.

\textbf{Baselines.}
We compare Clew with ten learned selectors, each of which uses our labeled programs and selects 20 configurations before any build (Table~\ref{tab:selectors}).
To test the selection rule, we include three learned rankers that use the same kind of cost model as Clew but score the sampled configurations and select the top pick~\cite{B7}.
Three additional selectors replace the cost model with the tree-structured Parzen estimator (TPE) prior~\cite{TPE}, LightGBM~\cite{LightGBM} or the additive ridge, each fitted to the labels, and select the top pick from the sampled configurations in the same way.
The remaining four selectors reuse configurations.
Two nearest-neighbor priors~\cite{B9} and a coreset prior~\cite{B3} select the configurations of similar labeled programs, while the global coreset uses one list for all programs.
Random search needs no model and is reported as the exact expected smallest code size among $b$ measured configurations drawn at random~\cite{S1c}.
The oracle is the smallest code size among the sampled configurations of a program.

In contrast to the learned selectors, autotuners search on the program itself.
We evaluate the public implementations of five autotuners, SMAC3, OpenTuner, BOCS, BOCA and CompTuner~\cite{A7,A1,A6,A2,A3}, each of which searches over the tuned flags with \Oz{} as the starting point (Table~\ref{tab:autotuners}).
We also evaluate a variant with build feedback, which starts from the top pick of a five-model learned ranker, selects only from the sampled configurations and refits a Bayesian linear model after each build.
We compare this variant with the fixed list using an equivalence test with an equivalence margin of 0.5 percentage points.
Finally, four open large language models (LLMs)~\cite{C1,C2} each propose 20 configurations in build order from the source code (Table~\ref{tab:llm}).
The retrieval prompt adds similar training programs with their measured sizes to the zero-shot prompt (Appendix~\ref{sec:app-setup}).

\textbf{Transfer tests.}
We perform three tests with the same models, without retraining.
The first uses 11 held-out HPC packages, which were selected and recorded before any configuration was built (Table~\ref{tab:hpc}).
For each package, we use the build system provided with the package, replace the optimization flags of every C compile with \Oz{} or the tested configuration, and check the build with the test suite of the package or an output fingerprint.
We report the mean size reduction over the packages, where the code size of a package is the sum over its installed binaries.
The second test uses seven held-out NAS Parallel Benchmarks (NPB) programs~\cite{S2d,S2e} to evaluate the tradeoff between code size and runtime, with runtime reported relative to \Oz{}.
For NPB only, the sign rule and both searches minimize the sum of code size and a weighted instruction count, in one run.
The third covers GCC 13 and 15, AArch64, and five build settings, such as position-independent executables (PIE) and link-time optimization (LTO), each evaluated relative to \Oz{} in the same setting (Table~\ref{tab:transfer}).

\section{Results}\label{sec:results}
\subsection{First-Build Code Size}\label{sec:res-main}
\begin{table}[t]
\centering
\caption{\textbf{Without any prior builds, Clew produces smaller code than \Oz{} on average, and the ten learned selectors produce larger code.}}
\label{tab:selectors}
\footnotesize
\setlength{\tabcolsep}{5pt}
\begin{tabular}{@{}lrr@{}}
\toprule
 & \multicolumn{2}{c}{Size reduction over \Oz{} (\%) $\uparrow$} \\
\cmidrule(l){2-3}
Method & First build & 20 builds \\
\midrule
\textbf{Clew} & \textbf{1.03} & \textbf{6.25} \\
Random search & $-$14.27 & 4.63 \\
\addlinespace[2pt]
\multicolumn{3}{@{}l}{\textit{Learned selectors}} \\
Learned ranker & $-$2.33 & 5.83 \\
Learned ranker, 8 seeds & $-$2.47 & 5.76 \\
Learned ranker, 5-model ensemble & $-$0.81 & 5.59 \\
TPE prior & $-$2.92 & 4.20 \\
Additive ridge & $-$1.07 & 5.49 \\
LightGBM & $-$0.80 & 5.50 \\
Nearest-neighbor prior, $k{=}1$ & $-$2.03 & 5.07 \\
Nearest-neighbor prior, $k{=}8$ & $-$3.24 & 5.32 \\
Coreset prior & $-$1.27 & 5.45 \\
Global coreset & $-$1.95 & 5.71 \\
\bottomrule
\end{tabular}
\par\smallskip
{\footnotesize GCC 14 on x86-64, 115 flags, 91 C programs.\par}
\end{table}

\begin{figure}[t]
\centering
\includegraphics[width=\columnwidth]{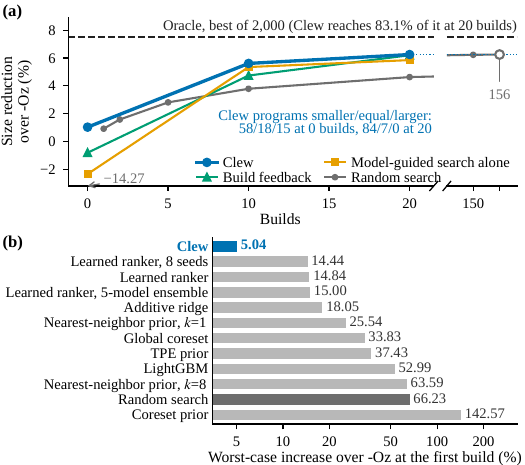}
\caption{\textbf{Fewer builds and the smallest worst-case increase.} (a) Clew reaches in 20 builds the size reduction that random search requires 156 builds to match. (b) Clew has the smallest worst-case increase.}
\label{fig:results}
\end{figure}

\begin{figure}[t]
\centering
\includegraphics[width=\columnwidth]{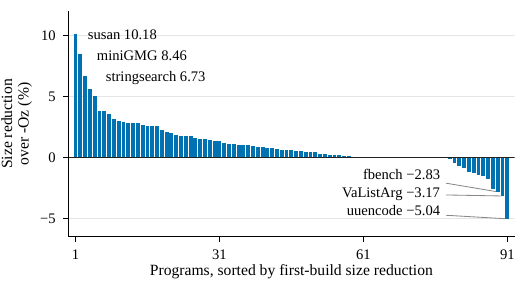}
\caption{\textbf{Most first builds are smaller than \Oz.} The median program's first build is 0.57\% smaller than \Oz, and the largest increase is on a small program.}
\label{fig:perprog}
\end{figure}

\phantomsection\label{sec:firstbuild}%
Without a prior build of the program, Clew's first build reduces code size by 1.03\% relative to \Oz{}, in geometric mean over the 91 C programs (Table~\ref{tab:selectors}).
The 95\% bootstrap interval of this reduction excludes zero (Table~\ref{tab:a10-uncertainty}).
For 58 of the programs, the code size of the first build is lower than with \Oz{} (Fig.~\ref{fig:perprog}).
The reduction does not depend on the five programs related to the training set, since excluding them yields a comparable mean (Table~\ref{tab:a4-subsets}).
In contrast, the first builds of all ten learned selectors and of random search are larger than with \Oz{} on average.

\phantomsection\label{sec:baselines}%
Is this increase caused by the cost model or by the selection rule?
The most direct comparison is with the three learned rankers, which use the same kind of cost model as Clew but select the top pick where Clew applies the sign rule.
All three increase first-build code size, by between 0.81\% and 2.47\% on average (Table~\ref{tab:selectors}), which points to the selection rule and not to the cost model.
When the model-guided or the independent search of Clew selects the first configuration in place of the sign rule, code size is also larger than with \Oz{} on average (Table~\ref{tab:ablations}).
The additive ridge also estimates per-flag effects, but it still increases code size on average.
This selector uses the same effects for all programs, ranks the sampled configurations by these effects and selects the top pick, and is therefore still subject to the optimizer's curse.
The advantage of Clew extends from the mean to the worst case, where its largest first-build increase on an individual program is lower than that of any learned selector (Fig.~\ref{fig:results}(b)).

\subsection{Why the Sign Rule Reduces Code Size}\label{sec:res-mechanism}
\begin{table}[t]
\centering
\caption{\textbf{Ablation results.} Every variant reduces code size less than the full Clew method at 20 builds.}
\label{tab:ablations}
\footnotesize
\setlength{\tabcolsep}{5pt}
\begin{tabular}{@{}lrr@{}}
\toprule
 & \multicolumn{2}{c}{Size reduction} \\
 & \multicolumn{2}{c}{over \Oz{} (\%) $\uparrow$} \\
\cmidrule(l){2-3}
Variant & First build & 20 builds \\
\midrule
\textbf{Clew} & \textbf{1.03} & \textbf{6.25} \\
\addlinespace[2pt]
\multicolumn{3}{@{}l}{\textit{Cost model and program embedding}} \\
IR2Vec program embedding & 0.70 & 4.19 \\
MLP trunk & 0.87 & 4.52 \\
Code-size head only & 0.81 & 4.93 \\
Unweighted training objective & 0.82 & 5.21 \\
\addlinespace[2pt]
\multicolumn{3}{@{}l}{\textit{Sign rule and model ensemble}} \\
Ensemble of two models & 0.93 & 6.08 \\
Single model + per-flag prior & 0.71 & 6.09 \\
Ensemble without per-flag prior & 0.38 & 6.05 \\
Random flags, no sign rule & $-$6.88 & 5.86 \\
Model-guided search alone & $-$2.34 & 5.85 \\
Independent search alone & $-$1.63 & 5.11 \\
20-flag configurations ranked by effects & 0.47 & 4.05 \\
\addlinespace[2pt]
\multicolumn{3}{@{}l}{\textit{Candidate list and build feedback}} \\
Independent search fills the list & 1.03 & 5.48 \\
Build feedback & $-$0.81 & 6.20 \\
\bottomrule
\end{tabular}
\end{table}

\begin{table}[t]
\centering
\caption{\textbf{Configuration ranking.}}
\label{tab:a5-ranking}
\footnotesize
\setlength{\tabcolsep}{5pt}
\begin{tabular}{@{}lrr@{}}
\toprule
 & Spearman & \\
Quantity & correlation & Programs \\
\midrule
\multicolumn{3}{@{}l}{\textit{(a) Per program, predicted vs measured size}} \\
Code-size head, single model & 0.568 & 91 \\
Model ensemble & 0.593 & 91 \\
Code-size head, multi-file programs & 0.603 & 43 \\
Code-size head, single-file programs & 0.537 & 48 \\
\addlinespace[2pt]
\multicolumn{3}{@{}l}{\textit{(b) Across programs, vs first-build reduction}} \\
\Oz{} code size & 0.34 & 91 \\
Number of source files & 0.41 & 91 \\
\bottomrule
\end{tabular}
\par\smallskip
{\footnotesize (a) Values are means over programs. Single-model results are averaged over five models.\par
In one run, eight settings of the model-guided search change the 20-build size reduction by at most 0.20 points.\par}
\end{table}

\phantomsection\label{sec:why}%
The first configuration changes few flags, and the reduction in code size could result from this low number alone.
To test this explanation, we change 26 randomly selected flags in every program, compared to a mean of about 20 in the first configuration.
The resulting code is 6.88\% larger than with \Oz{} on average (Table~\ref{tab:ablations}), so the low number of changes alone does not explain the reduction.

The sign rule succeeds in part because it requires less of the cost model than a top pick does.
A good top pick requires the model to identify the best among thousands of complete configurations, whereas the sign rule requires only the sign of each effect.
In ranking complete configurations, the model ensemble achieves moderate accuracy, measured as the mean Spearman correlation across programs (Table~\ref{tab:a5-ranking}).
This accuracy is nevertheless sufficient for the sign rule, which reduces code size by 0.38\% on average even without the per-flag prior (Table~\ref{tab:ablations}).

In addition, a top pick is restricted to a sample of configurations, a restriction that does not apply to the sign rule.
To isolate the effect of this restriction, we use one additive model in two ways, either to rank the 2,000 sampled configurations or to select its minimum over all configurations, which is Clew's first configuration.
On average, the top pick of the sample yields code 0.45\% larger than with \Oz{}, while the minimum over all configurations yields smaller code than with \Oz{} (Table~\ref{tab:a7-selection}, reasons in Appendix~\ref{sec:app-mechanism}).
Access to all configurations is not sufficient by itself, since an unrestricted search with one cost model changes 23.6 flags on average but still yields code 1.08\% larger than with \Oz{}.

\subsection{Candidate List}\label{sec:list}
\begin{table}[t]
\centering
\caption{\textbf{Builds required to match Clew's size reduction.}}
\label{tab:autotuners}
\footnotesize
\setlength{\tabcolsep}{4pt}
\begin{tabular}{@{}lccc@{}}
\toprule
 & \multicolumn{2}{c}{Builds to match Clew at} & Clew $-$ autotuner, \\
\cmidrule(lr){2-3}
Autotuner & 10 builds & 20 builds & 20 builds (points) \\
\midrule
SMAC3~\cite{A7} & 60 [54, 68] & 73 [63, 83] & 1.81 [1.48, 2.17] \\
CompTuner~\cite{A3} & 50 [33, 53] & 57 [52, 65] & 1.55 [1.19, 1.92] \\
OpenTuner~\cite{A1} & 21 [19, 26] & 29 [24, 37] & 0.90 [0.48, 1.31] \\
BOCS~\cite{A6} & 21 [17, 25] & 28 [24, 32] & 0.64 [0.33, 0.96] \\
BOCA~\cite{A2} & 17 [14, 20] & 22 [20, 26] & 0.22 [$-$0.12, 0.56] \\
\bottomrule
\end{tabular}
\par\smallskip
{\footnotesize On 90 programs (all but CRC32), Clew reaches 5.59\% at 10 and 6.21\% at 20 builds. Brackets indicate 95\% bootstrap intervals.\par}
\end{table}

With 20 builds, Clew achieves a mean reduction in code size of 6.25\%, which is most of the reduction of the oracle, although the oracle requires 2,000 builds per program (Fig.~\ref{fig:results}(a)).
At this number of builds, code size is lower than with \Oz{} for the majority of the programs (Table~\ref{tab:a2-runs}).
Because autotuners and random search do not select a configuration before the first build, we compare them with Clew by the number of builds each requires to match Clew's mean reduction at 20 builds.
The autotuners require 22 to 73 builds per program (90 programs, Table~\ref{tab:autotuners}), and random search requires 156 (all 91 programs).

With one build, the selected configuration must be good on average.
With 20 builds, only the best configuration counts, which leaves room for later configurations that change many more flags than the first.
In agreement with this, a list in which every configuration has 20 changed flags achieves a lower mean reduction of 4.05\% (Table~\ref{tab:ablations}).
The model-guided search provides most of the list, and using the independent search in its place decreases the mean reduction from 6.25\% to 5.48\%.

The list does not use the code sizes measured during its builds, so a method that learns from these sizes might be expected to achieve a larger reduction.
However, the variant with build feedback matches the fixed list at 20 builds, with a mean reduction of 6.20\% compared to 6.25\% (Table~\ref{tab:ablations}), a difference within the equivalence margin (test in Appendix~\ref{sec:app-uncertainty}), and achieves only 4.74\% at 10 builds, compared to 5.61\%.
In addition, the builds of the fixed list can be executed in parallel.

\subsection{Components of Clew}\label{sec:res-components}
\begin{figure}[t]
\centering
\includegraphics[width=\columnwidth]{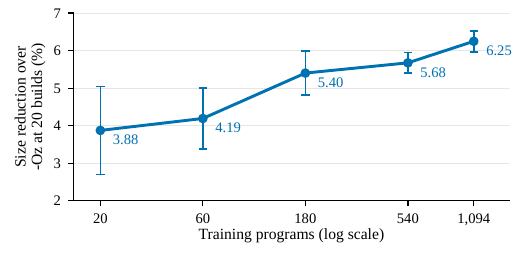}
\caption{\textbf{At 20 builds, size reduction over \Oz grows with each larger training set.} Error bars show the standard deviation across runs.}
\label{fig:scaling}
\end{figure}

\textbf{Cost model and program embedding.}\phantomsection\label{sec:costmodel}
We conduct an ablation study in which one component is changed at a time, and report the first build and the list at 20 builds (Table~\ref{tab:ablations}).
Among four changes to the model, the largest loss at 20 builds occurs when IR2Vec~\cite{R2}, another embedding computed from LLVM IR, replaces the code language model and decreases the mean reduction to 4.19\%.
The losses are smaller for the other three changes, namely a multilayer perceptron (MLP) trunk in place of the attention network, a model with the code-size head only, and an unweighted training objective.

\textbf{Model ensemble and prior.}\phantomsection\label{sec:res-signrule}
The first-build reduction decreases as the ensemble becomes smaller, from 1.03\% with four models to 0.71\% with one, and two models yield an intermediate value (Table~\ref{tab:ablations}).

\textbf{Training-set scaling.}\phantomsection\label{sec:scaling}
At 20 builds, the mean reduction of the list increases with each larger training set, from 3.88\% with 20 programs to 6.25\% with 1,094 (Fig.~\ref{fig:scaling}).

\subsection{Transfer Without Retraining}\label{sec:res-transfer}
\begin{table}[t]
\centering
\caption{\textbf{Benchmark subsets and byte weighting.} The first build is smaller than \Oz{} in every row.}
\label{tab:a4-subsets}
\footnotesize
\setlength{\tabcolsep}{3pt}
\begin{tabular}{@{}lrrr@{}}
\toprule
 & & \multicolumn{2}{c}{Size reduction (\%) $\uparrow$} \\
\cmidrule(l){3-4}
Subset or weighting & Programs & First build & 20 builds \\
\midrule
All programs, byte-weighted & 91 & 2.11 & 8.50 \\
Without constpool & 90 & 1.04 & 5.11 \\
10 KB or more, without constpool & 17 & 2.62 & 2.80 \\
cBench & 16 & 2.63 & 6.72 \\
MiBench & 6 & 2.25 & 9.57 \\
LLVM SingleSource & 37 & 0.24 & 7.30 \\
LLVM MultiSource & 32 & 0.89 & 4.13 \\
Multi-file programs & 43 & 1.62 & 4.55 \\
Ten or more files & 12 & 1.93 & 2.04 \\
Single-file programs & 48 & 0.49 & 7.74 \\
Unrelated to training set & 86 & 1.09 & 6.16 \\
\bottomrule
\end{tabular}
\par\smallskip
{\footnotesize Reduction over \Oz{} uses total bytes for the byte-weighted row and the geometric mean of size ratios elsewhere.\par}
\end{table}

\begin{table}[t]
\centering
\caption{\textbf{Clew on held-out HPC packages, without retraining.}}
\label{tab:hpc}
\footnotesize
\setlength{\tabcolsep}{5pt}
\begin{tabular}{@{}lrrr@{}}
\toprule
 & \Oz{} code & \multicolumn{2}{c}{Size reduction over \Oz{} (\%) $\uparrow$} \\
\cmidrule(l){3-4}
Package & (KB) & First build & 20 builds \\
\midrule
MPICH     & 9,397  & 6.69 & 6.69 \\
PETSc     & 11,953 & 0.89 & 0.89 \\
hypre     & 3,305  & 0.49 & 0.94 \\
HDF5      & 3,262  & 0.33 & 0.33 \\
FFTW      & 783    & 2.15 & 5.95 \\
SUNDIALS  & 986    & $-$0.20 & 0.00 \\
SuperLU   & 341    & 0.92 & 1.13 \\
netCDF-C  & 573    & 0.42 & 0.42 \\
METIS     & 254    & 1.20 & 1.20 \\
XSBench   & 12     & 2.06 & 5.27 \\
CoMD      & 24     & 3.08 & 3.08 \\
\midrule
\multicolumn{2}{@{}l}{Mean over packages} & \textbf{1.64} & \textbf{2.36} \\
\multicolumn{3}{@{}l}{Random search, mean over packages} & 0.16 \\
\multicolumn{2}{@{}l}{Mean without MPICH} & 1.13 & 1.92 \\
\multicolumn{2}{@{}l}{Byte-weighted} & 2.54 & 2.70 \\
\multicolumn{2}{@{}l}{Smaller / equal / larger} & 10 / 0 / 1 & 10 / 1 / 0 \\
\bottomrule
\end{tabular}
\par\smallskip
{\footnotesize The 10-build mean is 2.11\%. Random configurations with as many changed flags as the first configuration produce code 11.3\% larger than \Oz{} on average.\par}
\end{table}

\begin{table}[t]
\centering
\caption{\textbf{Held-out NPB programs.} On five of seven programs the first build is smaller than \Oz{}.}
\label{tab:npb}
\footnotesize
\setlength{\tabcolsep}{3.5pt}
\textit{(a) First build, size reduction over \Oz{} (\%) $\uparrow$}\par\smallskip
\begin{tabular}{@{}rrrrrrrr@{}}
\toprule
bt & cg & ep & ft & lu & mg & sp & Geometric mean \\
\midrule
5.64 & 5.40 & $-$0.76 & 2.26 & 6.46 & $-$1.72 & 10.17 & \textbf{4.00} \\
\bottomrule
\end{tabular}
\par\medskip
\setlength{\tabcolsep}{5pt}
\textit{(b) Code size and runtime of selected configurations}\par\smallskip
\begin{tabular}{@{}lrr@{}}
\toprule
 & Size reduction & Runtime \\
Configuration & over \Oz{} (\%) $\uparrow$ & vs \Oz{} ($\times$) $\downarrow$ \\
\midrule
\Othree & $-$93.33 & 0.912 \\
First build & 4.00 & 1.093 \\
\multicolumn{3}{@{}l}{Runtime-weighted pick} \\
\quad 10 builds & 0.82 & 0.999 \\
\quad 20 builds & \textbf{0.74} & \textbf{0.984} \\
\bottomrule
\end{tabular}
\par\smallskip
{\footnotesize All 133 list binaries pass the NPB output check.\par}
\end{table}

\begin{table}[t]
\centering
\caption{\textbf{Clew's candidate list transfers without retraining to other GCC versions and build settings.}}
\label{tab:transfer}
\footnotesize
\setlength{\tabcolsep}{3.5pt}
\begin{tabular}{@{}lrrr@{}}
\toprule
 & First build & 20 builds & Clew $-$ random \\
Setting & (\%) $\uparrow$ & (\%) $\uparrow$ & search (points) \\
\midrule
GCC 14 (control) & 1.02 [0.58, 1.48] & 6.21 & 1.58 [1.28, 1.90] \\
GCC 13 & 1.21 [0.65, 1.89] & 6.52 & 1.53 [1.23, 1.84] \\
GCC 15 & 0.78 [0.28, 1.31] & 6.10 & 1.55 [1.26, 1.85] \\
Section GC & 0.97 [0.51, 1.47] & 6.19 & 1.46 [1.17, 1.78] \\
PIE & 0.75 [0.25, 1.24] & 5.53 & 1.44 [1.15, 1.76] \\
x86-64-v3 & 1.05 [0.41, 1.82] & 6.15 & 1.54 [1.24, 1.86] \\
LTO & n.s. & 5.34 & 1.62 [1.27, 2.01] \\
LTO + section GC & 0.32 [$-$0.38, 0.99] & 5.41 & 1.58 [1.22, 1.95] \\
AArch64 & n.s. & 2.92 & 0.65 [0.45, 0.86] \\
\bottomrule
\end{tabular}
\par\smallskip
{\footnotesize 90 programs (89 on AArch64). Brackets: 95\% bootstrap intervals. GC: garbage collection. n.s.: interval includes zero. For x86-64-v3, 20 of 450 first builds fail the output check and count as \Oz{}.\par}
\end{table}

\textbf{Held-out HPC packages and NPB.}\phantomsection\label{sec:hpc}
The code size of Clew's first build is lower than with \Oz{} for ten of the 11 held-out packages, and the mean reduction over all 11 is 1.64\% (Table~\ref{tab:hpc}).
A mean reduction of 1.13\% remains after excluding MPICH, the package with the largest reduction.
All first builds pass the checks of their packages.
At 20 builds, Clew's list achieves a mean reduction of 2.36\%, compared to 0.16\% for random search.

On the seven held-out NPB programs, the first build reduces code size by 4.00\% in geometric mean and runs 1.093 times as long as \Oz{} (Table~\ref{tab:npb}).
When measured runtime is weighted three times as heavily as size (Appendix~\ref{sec:app-npb}), the code selected at 20 builds has both a lower code size and a lower runtime than \Oz{} in geometric mean.

\textbf{Other GCC versions and build settings.}\phantomsection\label{sec:transfer}
In every setting, including GCC 13, GCC 15 and AArch64, the mean reduction at 20 builds is higher than that of random search, by 0.65 to 1.62 percentage points (Table~\ref{tab:transfer}).
The first build is 0.75 to 1.21\% smaller than with \Oz{} in the x86-64 settings without LTO, whereas with LTO and on AArch64 the interval includes zero.

\subsection{Other Comparisons}\label{sec:res-other}
\begin{table*}[t]
\centering
\caption{\textbf{Clew against the nine closest prior works.} No other work in the table predicts each flag's effect on the unseen program without building it.}
\label{tab:novelty}
\footnotesize
\setlength{\tabcolsep}{4pt}
\begin{tabular}{@{}l*{9}{c}@{}}
\toprule
Work & \begin{tabular}[b]{@{}c@{}}GCC\\flags\end{tabular} & \begin{tabular}[b]{@{}c@{}}Size\\vs \Oz{}\end{tabular} & \begin{tabular}[b]{@{}c@{}}Linked\\program\end{tabular} & \begin{tabular}[b]{@{}c@{}}Unseen\\programs\end{tabular} & \begin{tabular}[b]{@{}c@{}}Zero\\builds\end{tabular} & \begin{tabular}[b]{@{}c@{}}Zero-build\\below \Oz{}\end{tabular} & \begin{tabular}[b]{@{}c@{}}Per-flag\\decision\end{tabular} & \begin{tabular}[b]{@{}c@{}}Effects\\predicted\end{tabular} & \begin{tabular}[b]{@{}c@{}}List of\\$\le$20 builds\end{tabular} \\
\midrule
Combined Elimination~\cite{A10} & \cmark & \xmark & \xmark & \xmark & \xmark & \xmark & \cmark & \xmark & \xmark \\
Haneda et al.~\cite{A12} & \cmark & \xmark & \xmark & \xmark & \xmark & \xmark & \cmark & \xmark & \xmark \\
WarmTuner~\cite{B8} & \cmark & \xmark & \xmark & \cmark & \xmark & \xmark & \cmark & \xmark & \xmark \\
PredComp~\cite{B7} & \cmark & \xmark & \xmark & \cmark & \cmark & \xmark & \xmark & \xmark & \xmark \\
\texttt{-OmL}~\cite{B12} & \cmark & \cmark & \xmark & \xmark & \xmark & \xmark & \xmark & \xmark & \xmark \\
LLM Compiler~\cite{C2} & \xmark & \cmark & \xmark & \cmark & \cmark & \cmark & \xmark & \xmark & \xmark \\
GCC cost model~\cite{B1} & \cmark & \xmark & \xmark & \cmark & \xmark & \xmark & \xmark & \xmark & \xmark \\
Coreset-NVP~\cite{B3} & \xmark & \cmark & \xmark & \cmark & \xmark & \xmark & \xmark & \xmark & \xmark \\
GBFT~\cite{A5} & \cmark & \cmark & \xmark & \xmark & \xmark & \xmark & \xmark & \xmark & \xmark \\
\midrule
\textbf{Clew (ours)} & \cmark & \cmark & \cmark & \cmark & \cmark & \cmark & \cmark & \cmark & \cmark \\
\bottomrule
\end{tabular}
\par\smallskip
{\footnotesize Rows ordered closest first, by mechanism and setting. \cmark{} indicates a demonstrated property. \xmark{} indicates a property not demonstrated or reported.\par}
\end{table*}

\begin{table}[t]
\centering
\caption{\textbf{Clew's first build produces smaller code than the open LLMs tested.}}
\label{tab:llm}
\footnotesize
\setlength{\tabcolsep}{4pt}
\begin{tabular}{@{}llrr@{}}
\toprule
 & & \multicolumn{2}{c}{Size reduction} \\
 & & \multicolumn{2}{c}{over \Oz{} (\%) $\uparrow$} \\
\cmidrule(l){3-4}
Model & Prompt & First build & 20 builds \\
\midrule
\multicolumn{2}{@{}l}{\textbf{Clew}} & \textbf{1.02} & \textbf{6.21} \\
\addlinespace[2pt]
Qwen2.5-Coder-32B & zero-shot & $-$1.17 & 2.01 \\
                  & retrieval & $-$0.99 & 1.65 \\
Qwen3-Coder-30B   & zero-shot & $-$1.33 & 0.82 \\
                  & retrieval & $-$0.62 & 1.16 \\
gpt-oss-20b       & zero-shot & $-$0.33 & 0.81 \\
                  & retrieval & $-$1.66 & 1.54 \\
Qwen3.8-27B       & zero-shot & 0.21 & 0.78 \\
                  & retrieval & 0.01 & 0.34 \\
\bottomrule
\end{tabular}
\par\smallskip
{\footnotesize 90 programs.\par}
\end{table}

\begin{table}[t]
\centering
\caption{\textbf{Cost of Clew.} When builds take minutes, those saved over random search repay the training cost within a few programs.}
\label{tab:cost}
\footnotesize
\setlength{\tabcolsep}{5pt}
\begin{tabular}{@{}lrl@{}}
\toprule
Item & Value & Unit \\
\midrule
\multicolumn{3}{@{}l}{\textit{Per program, no build}} \\
Encoding, with IR generation & 5.09 & s \\
Scoring 2,000 configurations & 0.10 & s per model \\
Model-guided search (median) & 1.6 & s \\
Independent search (median) & 9.3 & s \\
Picking the first configuration & $<$6 & s \\
\addlinespace[2pt]
\multicolumn{3}{@{}l}{\textit{Training, once}} \\
Training labels & 2.68 & compile-hours \\
Training per model & $\le$1.5 & GPU-hours \\
\addlinespace[2pt]
\multicolumn{3}{@{}l}{\textit{Break-even against random search}} \\
At 60 s per build & 4 & programs \\
At 600 s per build & $<$1 & program \\
\addlinespace[2pt]
\multicolumn{3}{@{}l}{\textit{HPC packages}} \\
Build, install and test all 11 packages & $\approx$33 & min \\
\bottomrule
\end{tabular}
\end{table}

\begin{table}[t]
\centering
\caption{\textbf{Time an autotuner takes to propose a configuration.}}
\label{tab:a3d-tunertime}
\footnotesize
\setlength{\tabcolsep}{5pt}
\begin{tabular}{@{}lr@{}}
\toprule
Step & Time (ms) \\
\midrule
\multicolumn{2}{@{}l}{\textit{Proposal}} \\
SMAC3 & 810 \\
OpenTuner & 60 \\
BOCS & 41,800 \\
BOCA & 1,010 \\
CompTuner & 100 \\
\addlinespace[2pt]
\multicolumn{2}{@{}l}{\textit{Build and run of one configuration}} \\
Median & 390--470 \\
\bottomrule
\end{tabular}
\par\smallskip
{\footnotesize 90 programs. Every autotuner run completed, and the first build of each run matched the corresponding \Oz{} code size in our benchmark.\par}
\end{table}

\textbf{Large language models.}\phantomsection\label{sec:llm}
For each of the four LLMs, with either prompt, the mean first-build reduction is at least 0.81 percentage points lower than that of Clew (Table~\ref{tab:llm}).
At 20 builds, even random search, with a mean reduction of 4.56\% on the programs of this table, achieves a higher mean reduction than every LLM list.

\textbf{Cost.}\phantomsection\label{sec:cost}
Clew selects the first configuration of a benchmark program in under 6~s on one GPU, without a build (Table~\ref{tab:cost}).
Three of the five autotuners require more time to propose a configuration than to build and run it (Table~\ref{tab:a3d-tunertime}).
At 60~s per build, the one-time cost of labeling and training is amortized after about four programs, because Clew requires fewer builds than random search (Appendix~\ref{sec:app-tuners}).

\section{Related Work}\label{sec:related}
The selection rule of Clew originates in per-program search, and its per-flag effects come from cost models trained on other programs.
Table~\ref{tab:novelty} compares Clew with the nine most closely related works.

\textbf{Per-program search.}
Autotuners build and measure configurations of the program itself~\cite{A4,A14,A15a,A15b,A15c,A7,A6,A8}.
Among those for GCC, autotuners such as OpenTuner, BOCA and CompTuner train any model they use on these measurements~\cite{A1,A2,A3}.
Within 100 builds, the GCC autotuner GBFT, applied to code size, reports a reduction of 8 to 13\% relative to \Oz{} on its benchmark~\cite{A5}.
Other methods decide on each flag separately, as Clew does.
Combined Elimination measures flag effects with builds of the program, starting from \Othree{}~\cite{A10}, and Haneda et al.\ select flags by their measured effects, reducing code size by up to 30\% relative to \Os{}~\cite{A11,A12}.

\textbf{Learned selection across programs.}
A model trained on other programs can propose a configuration for an unseen program with few or no builds of that program~\cite{B5,B4,B2,B13}.
For LLVM, Coreset-NVP selects from a coreset of pass lists within 45 builds per unseen program~\cite{B3,R1}, and GRACE and CFSAT likewise evaluate coresets on the unseen program~\cite{B6,B14}.
These methods address phase ordering~\cite{N8,N4}, whereas Clew selects the GCC flags to change from \Oz{}.
For GCC, much of the work on learned selection targets runtime, including PredComp, OSL, Milepost and COBAYN with \Othree{} as the baseline~\cite{B7,B9,B10,B11}.
At the level of individual flags, WarmTuner warm-starts a runtime search with the predicted probability of enabling each flag~\cite{B8}.
For code size, \texttt{-OmL} selects flags per function, and the resulting code is smaller than with \Oz{} of GCC 13~\cite{B12}.
The most similar model is that of Shahzad et al., who also predict code size with a cost model~\cite{B1}.
They use it to evaluate configurations inside an autotuner, whereas Clew uses its predictions before any build.

\textbf{Large language models.}
An LLM trained on compiler code can take a program as input and generate a pass list directly~\cite{C1}.
With LLM Compiler, the code is smaller than with \Oz{} for 61\% of the MiBench object files and larger for 12\%~\cite{C2}.
The method therefore uses an \Oz{} backup, which requires a second build of each program~\cite{C2}.
Priority Sampling and Compiler-R1 also compile during selection~\cite{C3,C4}.

\textbf{Selection with learned cost models.}
The reliability of learned cost models is also a concern in tensor compilers, where AutoTVM and Ansor, for example, rank candidates by predicted cost and then measure the highest-ranked ones~\cite{D1,D2,D3}.
On the TenSet dataset, a model with low error or high $R^2$ can select a worse candidate than a model trained with a ranking loss~\cite{D4}.
On the TpuGraphs dataset, the top pick is 10 to 20\% slower than the best known configuration~\cite{D5}.
Offline model-based optimization, in which a design is optimized against a learned objective without new measurements, addresses such poor selections by training a conservative objective or by restricting the search to the region where the model is considered reliable~\cite{D8,D10}.
Clew instead leaves the trained cost model unmodified and changes the selection rule.

\section{Limitations}\label{sec:limits}
The sign rule applies where flags can be decided separately, and these separate decisions rest on the near-additivity of code size.
Objectives or flag sets with stronger interactions would also require predicting the effects of flag pairs.
The rule selects between two states of a flag, so flags with numeric values would require an extension to more than two.

Our cost models are trained on properties measured at compile time and do not predict runtime.
On NPB, size and runtime are therefore balanced only after the listed binaries have been timed (Table~\ref{tab:npb}).
A cost model trained jointly on code size and runtime would allow Clew to balance both before any build.

\section{Conclusion}\label{sec:conclusion}
Because flag changes have nearly additive effects on code size, cost models that predict the code size of complete configurations can provide a separate decision on each individual flag for an unseen program, before its first build.
On 91 C programs, the first build of Clew reduces code size by 1.03\% relative to \Oz{} in geometric mean, whereas the first builds of all ten evaluated learned selectors increase code size on average.
Developers who can afford additional builds obtain a short candidate list from the same models.
Without retraining, this list outperforms random search at 20 builds on held-out HPC packages and for other GCC versions and build settings.

\clearpage
\bibliographystyle{IEEEtran}
\bibliography{refs}

\begin{thebibliography}{10}
\providecommand{\url}[1]{#1}
\csname url@samestyle\endcsname
\providecommand{\newblock}{\relax}
\providecommand{\bibinfo}[2]{#2}
\providecommand{\BIBentrySTDinterwordspacing}{\spaceskip=0pt\relax}
\providecommand{\BIBentryALTinterwordstretchfactor}{4}
\providecommand{\BIBentryALTinterwordspacing}{\spaceskip=\fontdimen2\font plus
\BIBentryALTinterwordstretchfactor\fontdimen3\font minus
  \fontdimen4\font\relax}
\providecommand{\BIBforeignlanguage}[2]{{%
\expandafter\ifx\csname l@#1\endcsname\relax
\typeout{** WARNING: IEEEtran.bst: No hyphenation pattern has been}%
\typeout{** loaded for the language `#1'. Using the pattern for}%
\typeout{** the default language instead.}%
\else
\language=\csname l@#1\endcsname
\fi
#2}}
\providecommand{\BIBdecl}{\relax}
\BIBdecl

\bibitem{N1}
S.~Kanev, J.~P. Darago, K.~Hazelwood, P.~Ranganathan, T.~Moseley, G.-Y. Wei,
  and D.~Brooks, ``Profiling a warehouse-scale computer,'' in \emph{Proceedings
  of the 42nd Annual International Symposium on Computer Architecture (ISCA)},
  2015, pp. 158--169.

\bibitem{Chabbi}
M.~Chabbi, J.~Lin, and R.~Barik, ``An experience with code-size optimization
  for production {iOS} mobile applications,'' in \emph{International Symposium
  on Code Generation and Optimization (CGO)}, 2021, pp. 363--377.

\bibitem{N6}
{E4S Project}, ``{E4S}: The extreme-scale scientific software stack,''
  \url{https://e4s.io}, 2024, spack-based software distribution offered as
  source builds, binary caches and container images.

\bibitem{N4}
{Free Software Foundation}, ``Options that control optimization, {GCC} 14.2
  manual,''
  \url{https://gcc.gnu.org/onlinedocs/gcc-14.2.0/gcc/Optimize-Options.html},
  2024.

\bibitem{A12}
M.~Haneda, P.~M.~W. Knijnenburg, and H.~A.~G. Wijshoff, ``Code size reduction
  by compiler tuning,'' in \emph{Embedded Computer Systems: Architectures,
  Modeling, and Simulation (SAMOS), Lecture Notes in Computer Science}, 2006,
  pp. 186--195.

\bibitem{N7}
Z.~Wang and M.~F.~P. O'Boyle, ``Machine learning in compiler optimization,''
  \emph{Proceedings of the IEEE}, vol. 106, no.~11, pp. 1879--1901, 2018.

\bibitem{A5}
R.~Sajjadinasab, S.~Arora, U.~Drepper, A.~Sanaullah, and M.~C. Herbordt, ``A
  graph-based algorithm for optimizing {GCC} compiler flag settings,'' in
  \emph{IEEE High Performance Extreme Computing Conference (HPEC)}, 2024, pp.
  1--8.

\bibitem{N8}
A.~H. Ashouri, W.~Killian, J.~Cavazos, G.~Palermo, and C.~Silvano, ``A survey
  on compiler autotuning using machine learning,'' \emph{ACM Computing
  Surveys}, vol.~51, no.~5, pp. 1--42, 2018.

\bibitem{B1}
H.~Shahzad, A.~Sanaullah, S.~Arora, U.~Drepper, and M.~C. Herbordt, ``A neural
  network based {GCC} cost model for faster compiler tuning,'' in \emph{IEEE
  High Performance Extreme Computing Conference (HPEC)}, 2024, pp. 1--9.

\bibitem{D2}
L.~Zheng, C.~Jia, M.~Sun, Z.~Wu, C.~H. Yu, A.~Haj-Ali, Y.~Wang, J.~Yang,
  D.~Zhuo, K.~Sen, J.~E. Gonzalez, and I.~Stoica, ``Ansor: Generating
  high-performance tensor programs for deep learning,'' in \emph{14th USENIX
  Symposium on Operating Systems Design and Implementation (OSDI)}, 2020,
  arXiv:2006.06762.

\bibitem{B7}
B.~Gao, Z.~Wang, M.~Yao, Z.~Xue, X.~Chen, D.~Li, and Y.~Guo, ``{PredComp}:
  Predicting compiler optimization options with multi-stage learning,''
  \emph{ACM Transactions on Architecture and Code Optimization (TACO)},
  vol.~23, no.~2, pp. 1--25, 2026.

\bibitem{B9}
T.~Burgstaller, D.~Garber, V.-M. Le, and A.~Felfernig, ``Optimization space
  learning: A lightweight, noniterative technique for compiler autotuning,'' in
  \emph{Proceedings of the 28th ACM International Systems and Software Product
  Line Conference (SPLC)}, 2024, pp. 36--46.

\bibitem{B3}
\BIBentryALTinterwordspacing
Y.~Liang, K.~Stone, A.~Shameli, C.~Cummins, M.~Elhoushi, J.~Guo, B.~Steiner,
  X.~Yang, P.~Xie, H.~Leather, and Y.~Tian, ``Learning compiler pass orders
  using coreset and normalized value prediction,'' in \emph{Proceedings of the
  40th International Conference on Machine Learning (ICML)}, ser. Proceedings
  of Machine Learning Research, vol. 202, 2023, pp. 20\,746--20\,762. [Online].
  Available: \url{https://proceedings.mlr.press/v202/liang23f.html}
\BIBentrySTDinterwordspacing

\bibitem{D7}
J.~E. Smith and R.~L. Winkler, ``The optimizer's curse: Skepticism and
  postdecision surprise in decision analysis,'' \emph{Management Science},
  vol.~52, no.~3, pp. 311--322, 2006.

\bibitem{A10}
Z.~Pan and R.~Eigenmann, ``Fast and effective orchestration of compiler
  optimizations for automatic performance tuning,'' in \emph{International
  Symposium on Code Generation and Optimization (CGO)}, 2006, pp. 319--332.

\bibitem{A11}
M.~Haneda, P.~M.~W. Knijnenburg, and H.~A.~G. Wijshoff, ``Automatic selection
  of compiler options using non-parametric inferential statistics,'' in
  \emph{International Conference on Parallel Architectures and Compilation
  Techniques (PACT)}, 2005, pp. 123--132.

\bibitem{R4}
B.~Lakshminarayanan, A.~Pritzel, and C.~Blundell, ``Simple and scalable
  predictive uncertainty estimation using deep ensembles,'' in \emph{Advances
  in Neural Information Processing Systems (NeurIPS)}, vol.~30, 2017,
  arXiv:1612.01474.

\bibitem{B8}
T.~Qiao, M.~Zhu, Z.~Sun, and D.~Hao, ``{WarmTuner}: Program-specific warm
  starts for compiler autotuning via offline-to-online reinforcement
  learning,'' 2026, arXiv:2607.25831.

\bibitem{R3}
B.~Hui, J.~Yang, Z.~Cui, J.~Yang, D.~Liu, L.~Zhang, T.~Liu, J.~Zhang, B.~Yu,
  K.~Lu, K.~Dang, Y.~Fan, Y.~Zhang, A.~Yang, R.~Men, F.~Huang, B.~Zheng,
  Y.~Miao, S.~Quan, Y.~Feng, X.~Ren, X.~Ren, J.~Zhou, and J.~Lin,
  ``{Qwen2.5-Coder} technical report,'' \emph{arXiv preprint arXiv:2409.12186},
  2024.

\bibitem{D1}
T.~Chen, L.~Zheng, E.~Yan, Z.~Jiang, T.~Moreau, L.~Ceze, C.~Guestrin, and
  A.~Krishnamurthy, ``Learning to optimize tensor programs,'' in \emph{Advances
  in Neural Information Processing Systems (NeurIPS)}, vol.~31, 2018,
  arXiv:1805.08166.

\bibitem{A7}
\BIBentryALTinterwordspacing
M.~Lindauer, K.~Eggensperger, M.~Feurer, A.~Biedenkapp, D.~Deng, C.~Benjamins,
  T.~Ruhkopf, R.~Sass, and F.~Hutter, ``{SMAC3}: A versatile {B}ayesian
  optimization package for hyperparameter optimization,'' \emph{Journal of
  Machine Learning Research}, vol.~23, no.~54, pp. 1--9, 2022. [Online].
  Available: \url{https://jmlr.org/papers/v23/21-0888.html}
\BIBentrySTDinterwordspacing

\bibitem{A2}
J.~Chen, N.~Xu, P.~Chen, and H.~Zhang, ``Efficient compiler autotuning via
  {B}ayesian optimization,'' in \emph{Proceedings of the 43rd International
  Conference on Software Engineering (ICSE)}, 2021, pp. 1198--1209.

\bibitem{S2a}
{LLVM Project}, ``test-suite guide,''
  \url{https://llvm.org/docs/TestSuiteGuide.html}, {LLVM} documentation page,
  accessed 2026-12-19.

\bibitem{S2b}
G.~Fursin, J.~Cavazos, M.~O'Boyle, and O.~Temam, ``{MiDataSets}: Creating the
  conditions for a more realistic evaluation of iterative optimization,'' in
  \emph{High Performance Embedded Architectures and Compilers (HiPEAC), Lecture
  Notes in Computer Science}, 2007, pp. 245--260, source of the cBench suite.

\bibitem{S2c}
M.~R. Guthaus, J.~S. Ringenberg, D.~Ernst, T.~M. Austin, T.~Mudge, and R.~B.
  Brown, ``{MiBench}: A free, commercially representative embedded benchmark
  suite,'' in \emph{Proceedings of the Fourth Annual IEEE International
  Workshop on Workload Characterization (WWC-4)}, 2001, pp. 3--14.

\bibitem{S1b}
B.~Efron, ``Bootstrap methods: Another look at the jackknife,'' \emph{The
  Annals of Statistics}, vol.~7, no.~1, pp. 1--26, 1979.

\bibitem{TPE}
\BIBentryALTinterwordspacing
J.~Bergstra, R.~Bardenet, Y.~Bengio, and B.~K{\'e}gl, ``Algorithms for
  hyper-parameter optimization,'' in \emph{Advances in Neural Information
  Processing Systems (NeurIPS)}, vol.~24, 2011. [Online]. Available:
  \url{https://papers.nips.cc/paper_files/paper/2011/hash/86e8f7ab32cfd12577bc2619bc635690-Abstract.html}
\BIBentrySTDinterwordspacing

\bibitem{LightGBM}
\BIBentryALTinterwordspacing
G.~Ke, Q.~Meng, T.~Finley, T.~Wang, W.~Chen, W.~Ma, Q.~Ye, and T.-Y. Liu,
  ``{LightGBM}: A highly efficient gradient boosting decision tree,'' in
  \emph{Advances in Neural Information Processing Systems (NeurIPS)}, vol.~30,
  2017. [Online]. Available:
  \url{https://papers.nips.cc/paper_files/paper/2017/hash/6449f44a102fde848669bdd9eb6b76fa-Abstract.html}
\BIBentrySTDinterwordspacing

\bibitem{S1c}
\BIBentryALTinterwordspacing
J.~Bergstra and Y.~Bengio, ``Random search for hyper-parameter optimization,''
  \emph{Journal of Machine Learning Research}, vol.~13, no.~10, pp. 281--305,
  2012. [Online]. Available: \url{https://jmlr.org/papers/v13/bergstra12a.html}
\BIBentrySTDinterwordspacing

\bibitem{A1}
J.~Ansel, S.~Kamil, K.~Veeramachaneni, J.~Ragan-Kelley, J.~Bosboom, U.-M.
  O'Reilly, and S.~Amarasinghe, ``{OpenTuner}: An extensible framework for
  program autotuning,'' in \emph{Proceedings of the 23rd International
  Conference on Parallel Architectures and Compilation Techniques (PACT)},
  2014, pp. 303--316.

\bibitem{A6}
\BIBentryALTinterwordspacing
R.~Baptista and M.~Poloczek, ``Bayesian optimization of combinatorial
  structures,'' in \emph{Proceedings of the 35th International Conference on
  Machine Learning (ICML)}, ser. Proceedings of Machine Learning Research,
  vol.~80, 2018, pp. 462--471. [Online]. Available:
  \url{https://proceedings.mlr.press/v80/baptista18a.html}
\BIBentrySTDinterwordspacing

\bibitem{A3}
M.~Zhu, D.~Hao, and J.~Chen, ``Compiler autotuning through multiple-phase
  learning ({CompTuner}),'' \emph{ACM Transactions on Software Engineering and
  Methodology (TOSEM)}, vol.~33, no.~4, pp. 1--38, 2024.

\bibitem{C1}
C.~Cummins, V.~Seeker, D.~Grubisic, M.~Elhoushi, Y.~Liang, B.~Roziere,
  J.~Gehring, F.~Gloeckle, K.~Hazelwood, G.~Synnaeve, and H.~Leather, ``Large
  language models for compiler optimization,'' 2023, arXiv:2309.07062.

\bibitem{C2}
C.~Cummins, V.~Seeker, D.~Grubisic, B.~Rozi{\`e}re, J.~Gehring, G.~Synnaeve,
  and H.~Leather, ``{LLM Compiler}: Foundation language models for compiler
  optimization,'' in \emph{Proceedings of the 34th ACM SIGPLAN International
  Conference on Compiler Construction (CC)}, 2025, pp. 141--153.

\bibitem{S2d}
D.~H. Bailey, E.~Barszcz, J.~T. Barton, D.~S. Browning, R.~L. Carter, L.~Dagum,
  R.~A. Fatoohi, P.~O. Frederickson, T.~A. Lasinski, R.~S. Schreiber, H.~D.
  Simon, V.~Venkatakrishnan, and S.~K. Weeratunga, ``The {NAS} parallel
  benchmarks,'' \emph{The International Journal of Supercomputing
  Applications}, vol.~5, no.~3, pp. 63--73, 1991.

\bibitem{S2e}
J.~L{\"o}ff, D.~Griebler, G.~Mencagli, G.~Araujo, M.~Torquati, M.~Danelutto,
  and L.~G. Fernandes, ``The {NAS} parallel benchmarks for evaluating {C++}
  parallel programming frameworks on shared-memory architectures,''
  \emph{Future Generation Computer Systems}, vol. 125, pp. 743--757, 2021.

\bibitem{R2}
S.~VenkataKeerthy, R.~Aggarwal, S.~Jain, M.~S. Desarkar, R.~Upadrasta, and
  Y.~N. Srikant, ``{IR2Vec}: {LLVM} {IR} based scalable program embeddings,''
  \emph{ACM Transactions on Architecture and Code Optimization (TACO)},
  vol.~17, no.~4, pp. 1--27, 2020.

\bibitem{B12}
H.~Shahzad, A.~Sanaullah, S.~Arora, U.~Drepper, and M.~Herbordt, ``Towards
  {-OmL}: A deep learning based approach for outperforming compiler defaults,''
  in \emph{IEEE High Performance Extreme Computing Conference (HPEC)}, 2025,
  pp. 1--8.

\bibitem{A4}
B.~Gao, M.~Yao, Z.~Wang, D.~Liu, D.~Li, X.~Chen, and Y.~Guo, ``{GroupTuner}:
  Efficient group-aware compiler auto-tuning,'' in \emph{Proceedings of the
  26th ACM SIGPLAN/SIGBED International Conference on Languages, Compilers, and
  Tools for Embedded Systems (LCTES)}, 2025, pp. 122--133.

\bibitem{A14}
W.~Li, B.~Gao, and W.-F. Wong, ``{CARBS}: Compiler autotuning via randomized
  biased search,'' in \emph{Proceedings of the 35th International Symposium on
  High-Performance Parallel and Distributed Computing (HPDC)}, 2026, pp.
  361--373.

\bibitem{A15a}
S.~Park, S.~Latifi, Y.~Park, A.~Behroozi, B.~Jeon, and S.~Mahlke, ``{SRTuner}:
  Effective compiler optimization customization by exposing synergistic
  relations,'' in \emph{International Symposium on Code Generation and
  Optimization (CGO)}, 2022, pp. 118--130.

\bibitem{A15b}
M.~Zhu and D.~Hao, ``Compiler auto-tuning via critical flag selection,'' in
  \emph{38th IEEE/ACM International Conference on Automated Software
  Engineering (ASE)}, 2023, pp. 1000--1011.

\bibitem{A15c}
M.~Zhu, Z.~Sun, and D.~Hao, ``{PDCAT}: Preference-driven compiler
  auto-tuning,'' \emph{Proceedings of the ACM on Software Engineering (FSE)},
  vol.~2, no. FSE, pp. 847--867, 2025.

\bibitem{A8}
C.~Cummins, B.~Wasti, J.~Guo, B.~Cui, J.~Ansel, S.~Gomez, S.~Jain, J.~Liu,
  O.~Teytaud, B.~Steiner, Y.~Tian, and H.~Leather, ``{CompilerGym}: Robust,
  performant compiler optimization environments for {AI} research,'' in
  \emph{International Symposium on Code Generation and Optimization (CGO)},
  2022, pp. 92--105.

\bibitem{B5}
C.~Deng, J.~Wu, N.~Feng, J.~Wang, and M.~Long, ``{CompilerDream}: Learning a
  compiler world model for general code optimization,'' in \emph{Proceedings of
  the 31st ACM SIGKDD Conference on Knowledge Discovery and Data Mining, Volume
  2 (KDD)}, 2025, pp. 486--497.

\bibitem{B4}
S.~Jain, Y.~Andaluri, S.~VenkataKeerthy, and R.~Upadrasta, ``{POSET-RL}: Phase
  ordering for optimizing size and execution time using reinforcement
  learning,'' in \emph{IEEE International Symposium on Performance Analysis of
  Systems and Software (ISPASS)}, 2022, pp. 121--131.

\bibitem{B2}
M.~Trofin, Y.~Qian, E.~Brevdo, Z.~Lin, K.~Choromanski, and D.~Li, ``{MLGO}: a
  machine learning guided compiler optimizations framework,'' 2021,
  arXiv:2101.04808.

\bibitem{B13}
A.~F. da~Silva, B.~N.~B. de~Lima, and F.~M.~Q. Pereira, ``Exploring the space
  of optimization sequences for code-size reduction: Insights and tools,'' in
  \emph{Proceedings of the 30th ACM SIGPLAN International Conference on
  Compiler Construction (CC)}, 2021, pp. 47--58.

\bibitem{R1}
\BIBentryALTinterwordspacing
C.~Cummins, Z.~V. Fisches, T.~Ben-Nun, T.~Hoefler, M.~F.~P. O'Boyle, and
  H.~Leather, ``{ProGraML}: A graph-based program representation for data flow
  analysis and compiler optimizations,'' in \emph{Proceedings of the 38th
  International Conference on Machine Learning (ICML)}, ser. Proceedings of
  Machine Learning Research, vol. 139, 2021, pp. 2244--2253. [Online].
  Available: \url{https://proceedings.mlr.press/v139/cummins21a.html}
\BIBentrySTDinterwordspacing

\bibitem{B6}
H.~Pan, C.~Zha, J.~Dong, M.~Xing, and Y.~Wu, ``{GRACE}: Cluster-specific
  sequence reuse for compiler auto-tuning,'' 2025, arXiv:2510.13176, v2.

\bibitem{B14}
H.~Pan, Y.~Wei, M.~Xing, Y.~Wu, and C.~Zhao, ``Towards efficient compiler
  auto-tuning: Leveraging synergistic search spaces,'' in \emph{Proceedings of
  the 23rd ACM/IEEE International Symposium on Code Generation and Optimization
  (CGO)}, 2025, pp. 614--627, called CFSAT in the text.

\bibitem{B10}
G.~Fursin, Y.~Kashnikov, A.~W. Memon, Z.~Chamski, O.~Temam, M.~Namolaru,
  E.~Yom-Tov, B.~Mendelson, A.~Zaks, E.~Courtois, F.~Bodin, P.~Barnard,
  E.~Ashton, E.~Bonilla, J.~Thomson, C.~K.~I. Williams, and M.~O'Boyle,
  ``{Milepost GCC}: Machine learning enabled self-tuning compiler,''
  \emph{International Journal of Parallel Programming}, vol.~39, no.~3, pp.
  296--327, 2011.

\bibitem{B11}
A.~H. Ashouri, G.~Mariani, G.~Palermo, E.~Park, J.~Cavazos, and C.~Silvano,
  ``{COBAYN}: Compiler autotuning framework using {B}ayesian networks,''
  \emph{ACM Transactions on Architecture and Code Optimization (TACO)},
  vol.~13, no.~2, pp. 1--25, 2016.

\bibitem{C3}
D.~Grubisic, V.~Seeker, G.~Synnaeve, H.~Leather, J.~Mellor-Crummey, and
  C.~Cummins, ``Priority sampling of large language models for compilers,'' in
  \emph{Proceedings of the 4th Workshop on Machine Learning and Systems
  (EuroMLSys)}, 2024, pp. 91--97.

\bibitem{C4}
H.~Pan, H.~Lin, H.~Luo, Y.~Liu, K.~Yao, L.~Zhang, M.~Xing, and Y.~Wu,
  ``{Compiler-R1}: Towards agentic compiler auto-tuning with reinforcement
  learning,'' in \emph{Advances in Neural Information Processing Systems
  (NeurIPS)}, vol.~38, 2025, pp. 98\,104--98\,126.

\bibitem{D3}
\BIBentryALTinterwordspacing
S.~J. Kaufman, P.~M. Phothilimthana, Y.~Zhou, C.~Mendis, S.~Roy, A.~Sabne, and
  M.~Burrows, ``A learned performance model for tensor processing units,'' in
  \emph{Proceedings of Machine Learning and Systems (MLSys)}, vol.~3, 2021, pp.
  387--400. [Online]. Available:
  \url{https://proceedings.mlsys.org/paper_files/paper/2021/hash/6bcfac823d40046dca25ef6d6d59cc3f-Abstract.html}
\BIBentrySTDinterwordspacing

\bibitem{D4}
\BIBentryALTinterwordspacing
L.~Zheng, R.~Liu, J.~Shao, T.~Chen, J.~E. Gonzalez, I.~Stoica, and A.~Haj-Ali,
  ``{TenSet}: A large-scale program performance dataset for learned tensor
  compilers,'' in \emph{Proceedings of the Neural Information Processing
  Systems Track on Datasets and Benchmarks (NeurIPS Datasets and Benchmarks)},
  vol.~1, 2021. [Online]. Available:
  \url{https://datasets-benchmarks-proceedings.neurips.cc/paper/2021/hash/a684eceee76fc522773286a895bc8436-Abstract-round1.html}
\BIBentrySTDinterwordspacing

\bibitem{D5}
P.~M. Phothilimthana, S.~Abu-El-Haija, K.~Cao, B.~Fatemi, M.~Burrows,
  C.~Mendis, and B.~Perozzi, ``{TpuGraphs}: A performance prediction dataset on
  large tensor computational graphs,'' in \emph{Advances in Neural Information
  Processing Systems (NeurIPS), Datasets and Benchmarks Track}, vol.~36, 2023,
  pp. 70\,355--70\,375, arXiv:2308.13490.

\bibitem{D8}
\BIBentryALTinterwordspacing
B.~Trabucco, A.~Kumar, X.~Geng, and S.~Levine, ``Conservative objective models
  for effective offline model-based optimization,'' in \emph{Proceedings of the
  38th International Conference on Machine Learning (ICML)}, ser. Proceedings
  of Machine Learning Research, vol. 139, 2021, pp. 10\,358--10\,368. [Online].
  Available: \url{https://proceedings.mlr.press/v139/trabucco21a.html}
\BIBentrySTDinterwordspacing

\bibitem{D10}
\BIBentryALTinterwordspacing
D.~Brookes, H.~Park, and J.~Listgarten, ``Conditioning by adaptive sampling for
  robust design,'' in \emph{Proceedings of the 36th International Conference on
  Machine Learning (ICML)}, ser. Proceedings of Machine Learning Research,
  vol.~97, 2019, pp. 773--782. [Online]. Available:
  \url{https://proceedings.mlr.press/v97/brookes19a.html}
\BIBentrySTDinterwordspacing

\end{thebibliography}
\clearpage

\renewcommand{\topfraction}{0.9}
\renewcommand{\bottomfraction}{0.8}
\renewcommand{\textfraction}{0.07}
\renewcommand{\floatpagefraction}{0.85}
\appendices
\section{Experimental Setup}\label{sec:app-setup}
\begin{table}[!htbp]
\centering
\caption{\textbf{Our benchmark.} Few sampled configurations produce smaller code than \Oz{}. A random configuration produces code 14.27\% larger than \Oz{} on average.}
\label{tab:a1-benchmark}
\footnotesize
\setlength{\tabcolsep}{5pt}
\begin{tabular}{@{}lp{4.3cm}@{}}
\toprule
Item & Value \\
\midrule
Programs & 91 C programs from LLVM SingleSource (37), LLVM MultiSource (32), cBench (16) and MiBench (6) \\
Compiler and flags & GCC 14.4.0; 115 flags, 88 on and 27 off at \Oz{} \\
Configurations & 2,000 per program (182,000); each flag changed from \Oz{} with probability 0.5; 57.5 flags changed on average \\
Output check & 181,459 of 182,000 pass (99.70\%) \\
\Oz{} code size & geometric mean 3,495 B; total 1,172,549 B \\
Smaller than \Oz{} & 14.35\% of passing configurations; none on 13 programs \\
Oracle & 7.52\% smaller than \Oz{} \\
Random configuration & 14.27\% larger than \Oz{} \\
Repeat builds & 0 size mismatches in 19,380 pairs \\
\bottomrule
\end{tabular}
\end{table}

\begin{table}[!htbp]
\centering
\caption{\textbf{Training, model and search settings.} The five cost models use the same settings except for the seed.}
\label{tab:a6-repro}
\footnotesize
\setlength{\tabcolsep}{5pt}
\begin{tabular}{@{}lp{5.6cm}@{}}
\toprule
Item & Value \\
\midrule
\multicolumn{2}{@{}l}{\textit{Labels}} \\
Labeled programs & 1,856 C source files, 39 configurations each (72,384 labels) \\
Label & code size of the object file (compile only, no link); 120~s limit per compile \\
Training set & 1,094 programs from six open-source C projects \\
\addlinespace[2pt]
\multicolumn{2}{@{}l}{\textit{Program embedding}} \\
Code language model & Qwen2.5-Coder-1.5B, weights frozen, applied to LLVM IR from Clang 22 at \texttt{-O0} \\
Embedding & 4,608 entries (1,536 each from mean-pooled final hidden state and two adapter outputs) \\
Adapters & attention pooling over the eight largest functions, at most 256 tokens each; trained on 30 labeled programs, then frozen \\
\addlinespace[2pt]
\multicolumn{2}{@{}l}{\textit{Cost model}} \\
Input tokens & 116 of width 128, one for the program and one per flag \\
Trunk & 3 pre-norm attention layers, 4 attention heads, feed-forward width 512 (GELU), dropout 0.1 \\
Pooling & mean over the tokens, then a 2-layer residual block of width 128 shared by all output heads \\
Output heads & 10 heads predicting log ratios to \Oz{} for code size (used by Clew), allocated and text sizes, compile CPU and wall time, and counts of instructions, branches, memory operations, divisions and weighted instructions \\
\addlinespace[2pt]
\multicolumn{2}{@{}l}{\textit{Training}} \\
Optimizer & AdamW, weight decay 0.01, gradient norm clipped at 1 \\
First stage & learning rate $3\times10^{-4}$, 100 epochs, cosine schedule, 5\% warm-up \\
Second stage & learning rate $5\times10^{-5}$, 30 more epochs on the same labels \\
Batch & all labels of one program \\
Loss & Huber (threshold 1) on errors divided by the standard deviation of each head's labels over all labeled programs \\
Head weights & 1 for compile CPU time and for division count; 1/8 for each of the other eight heads \\
Seeds & 0 to 4; a seed sets the initialization and a bootstrap resample of the training programs \\
\addlinespace[2pt]
\multicolumn{2}{@{}l}{\textit{Per-flag effects and prior}} \\
Per-flag effects & ridge fit to cost model predictions for the 2,000 configurations of $S_p$, $\lambda = 1$, no intercept \\
Per-flag prior & hierarchical linear model of all 1,856 labeled programs; expectation maximization, 40 rounds \\
\addlinespace[2pt]
\multicolumn{2}{@{}l}{\textit{Searches}} \\
Parallel searches & 166 per program \\
Steps & at most 12; each step scores the 24 changes with the best linear estimates \\
Changed flags & 51 to 64 at every step \\
Model-guided score & mean plus one standard deviation of a change's estimates over the running searches, if at least $\max(3, \lfloor 0.05q \rfloor)$ of the $q$ running searches can make it \\
Candidate list & first configuration, best independent end point, 18 best model-guided end points \\
\bottomrule
\end{tabular}
\par\smallskip
\end{table}

\textbf{Benchmark.}\phantomsection\label{sec:app-benchmark}
Table~\ref{tab:a1-benchmark} lists the sources of the 91 programs, the configuration sample and the output check.
Only 14.35\% of the sampled configurations that pass this check produce smaller code than \Oz{}.
The experiments on 90 programs exclude CRC32, because its input file is missing from the benchmark artifact used in these experiments.

\textbf{Reproducibility.}\phantomsection\label{sec:app-repro}
Table~\ref{tab:a6-repro} lists the settings of the labels, models, training and searches.
The code, the benchmark and the list of the 115 flags are available at \url{https://github.com/RS9977/Clew}.
A labeled program is one C source file of an open-source C project, compiled to an object file at \Oz{} and at 39 configurations sampled as in the benchmark.
Of the 1,856 labeled programs, 1,094 are used to train the cost models and 193 for validation.
The remaining 569 come from three other open-source C projects and are not used to train the cost models.
A label is the code size of the object file and therefore requires one compile and no link, whereas the code size of a benchmark program is that of the linked binary, obtained from its section headers with \texttt{llvm-readelf}.
Each compile uses the include paths and definitions of the project but omits its optimization and warning flags.
We retain a label only if the compiler exits normally within the time limit and the object file is readable.

For the open LLMs (Table~\ref{tab:llm}), the zero-shot prompt contains the task, the tuned flags with their \Oz{} states and the source code, and the retrieval prompt adds the five most similar training programs with their measured sizes.

The per-flag prior $\mathbf{w}$ of Equation~\eqref{eq:combined} is estimated by a hierarchical linear model fitted to all labeled programs, with the log ratios and configuration vectors centered on the means of each program over its labels.
In this model, the effect of a flag in a program is the sum of its effect in the prior and a deviation specific to the program.
The deviations are normally distributed with zero mean and a flag-specific variance, and the residuals share a single variance.
We initialize the prior with a ridge estimate and then apply expectation maximization, which updates the deviations, the prior and the variances in each round.
In contrast to this centered fit, the fit of the per-flag effects in Equation~\eqref{eq:effects} uses no centering and no intercept.
It therefore predicts a log ratio of 0 for \Oz{}, $\mathbf{x}=\mathbf{0}$, which matches the definition of the ratio, and its coefficients only approximate the averaged effects of Section~\ref{sec:effects}.

The model-guided search starts its parallel searches from random configurations, with the number of changed flags sampled from the training configurations (numbers of searches and steps in Table~\ref{tab:a6-repro}).
In both the model-guided and the independent search, a parallel search terminates early when none of the changes scored in a step has a negative score.
Each of the two searches returns the set of its distinct end points, ranked by the prediction of the search model.

A configuration that fails to build or to pass the check still counts as one build of the budget.
The \Oz{} build, which is required for the expected output and for every size ratio, is not one of the $b$ builds.
Training, scoring and both searches run on one node with NVIDIA L40S GPUs and an 18-core Intel \mbox{i9-10980XE}, using Ubuntu 20.04, Linux 5.15, Python 3.11 and PyTorch 2.5.1.

\FloatBarrier
\section{Main Results in Detail}\label{sec:app-results}
\begin{table}[!htbp]
\centering
\caption{\textbf{Standard deviations and bootstrap intervals of the main results.} The bootstrap interval for Clew's first-build size reduction excludes zero, as do the intervals for the paired differences in block (b).}
\label{tab:a10-uncertainty}
\footnotesize
\setlength{\tabcolsep}{4pt}
\begin{tabular}{@{}lrr@{}}
\toprule
\multicolumn{3}{@{}l}{\textit{(a) Clew, size reduction over \Oz{} (\%) $\uparrow$}} \\
Build budget & Mean $\pm$ sd & 95\% interval \\
\midrule
First build & 1.03 $\pm$ 0.09 & [0.59, 1.48] \\
10 builds & 5.61 $\pm$ 0.45 & [3.83, 8.37] \\
20 builds & 6.25 $\pm$ 0.28 & [4.43, 9.03] \\
\midrule
\multicolumn{3}{@{}l}{\textit{(b) Size reduction, Clew $-$ comparison (percentage points)}} \\
Comparison & Difference & 95\% interval \\
\midrule
\multicolumn{3}{@{}l}{\textit{First build}} \\
Single model + per-flag prior & 0.32 & [0.14, 0.51] \\
Ensemble without per-flag prior & 0.64 & [0.30, 1.01] \\
Random flags, no sign rule & 7.67 & [6.68, 8.68] \\
20-flag configurations ranked by effects & 0.55 & [0.02, 0.96] \\
\addlinespace[2pt]
\multicolumn{3}{@{}l}{\textit{20 builds}} \\
Random search & 1.62 & [1.33, 1.92] \\
Model-guided search alone & 0.40 & [0.22, 0.60] \\
Independent search alone & 1.14 & [0.91, 1.38] \\
20-flag configurations ranked by effects & 2.20 & [1.46, 3.00] \\
\midrule
\multicolumn{3}{@{}l}{\textit{(c) Equivalence with build feedback, 20 builds}} \\
Clew $-$ build feedback (90\% interval) & 0.05 & [$-$0.25, 0.35] \\
Equivalence test & $p = 0.012$ & \\
\bottomrule
\end{tabular}
\par\smallskip
{\footnotesize 91 programs. The standard deviation (sd) is over the five runs. Intervals are percentile bootstrap intervals over programs (10,000 resamples), 95\% except in block (c). The equivalence test uses a margin of 0.5 percentage points. We compute each difference after averaging each program's log ratios over the runs of each method. Tables~\ref{tab:selectors} and~\ref{tab:ablations} instead average the per-run size reductions, so subtracting their entries can yield a different result.\par}
\end{table}

\begin{table}[!htbp]
\centering
\caption{\textbf{Clew in each of its five runs.}}
\label{tab:a2-runs}
\footnotesize
\setlength{\tabcolsep}{4pt}
\textit{(a) Per run}\par\smallskip
\begin{tabular}{@{}crrrc@{}}
\toprule
 & \multicolumn{3}{c}{Size reduction over \Oz{} (\%) $\uparrow$} & First build: \\
\cmidrule(lr){2-4}
 & & & & smaller / \\
Run & First build & 10 builds & 20 builds & equal / larger \\
\midrule
1 & 1.08 & 5.47 & 6.40 & 49 / 29 / 13 \\
2 & 0.95 & 5.83 & 6.23 & 48 / 28 / 15 \\
3 & 0.92 & 4.91 & 5.77 & 49 / 28 / 14 \\
4 & 1.05 & 5.75 & 6.38 & 47 / 32 / 12 \\
5 & 1.14 & 6.10 & 6.46 & 51 / 28 / 12 \\
\bottomrule
\end{tabular}
\par\medskip
\setlength{\tabcolsep}{6pt}
\textit{(b) Program counts by code size relative to \Oz{}, after averaging the five runs}\par\smallskip
\begin{tabular}{@{}lrrr@{}}
\toprule
Builds & Smaller & Equal & Larger \\
\midrule
First build & 58 & 18 & 15 \\
10 builds & 82 & 9 & 0 \\
20 builds & 84 & 7 & 0 \\
\bottomrule
\end{tabular}
\par\smallskip
{\footnotesize 91 programs. Of the 9,100 configurations in the candidate lists, 20 fail to build or fail the output check.\par}
\end{table}

\phantomsection\label{sec:app-uncertainty}%
Table~\ref{tab:a10-uncertainty} reports the bootstrap intervals of Section~\ref{sec:main} and the standard deviations over the five runs.
Differences between methods are paired by program, that is, each bootstrap resample contains the same programs for both methods.
All paired differences from random search and from the variants of Clew in block (b) favor Clew, with intervals that exclude zero.
The first build also reduces mean code size in each of the runs (Table~\ref{tab:a2-runs}(a)).
Block (c) of Table~\ref{tab:a10-uncertainty} compares the fixed list with build feedback by two one-sided paired $t$-tests on the per-program differences at 20 builds, each at a significance level of 0.05.
The 90\% bootstrap interval of the difference, $-$0.25 to 0.35 percentage points, lies within the margin of 0.5, and the fixed list and build feedback are therefore equivalent at this margin.

\textbf{Benchmark subsets and byte weighting.}\phantomsection\label{sec:app-subsets}
In every subset of the benchmark, the first build reduces mean code size relative to \Oz{} (Table~\ref{tab:a4-subsets}).
The geometric mean assigns equal weight to all programs, regardless of their code size.
Weighted by bytes, the first-build reduction is 2.11\%.
One program, constpool, contributes 1.14 percentage points to the mean reduction at 20 builds.
Without it, the mean reduction is 5.11\% for Clew and 3.50\% for random search, a difference of 1.61 points compared to 1.62 on all 91 programs.

\begin{table}[!htbp]
\centering
\caption{\textbf{Random-search builds required to match each method's size reduction.} Random search needs more builds to match Clew at 20 builds than to match any other method.}
\label{tab:a3a-match}
\footnotesize
\setlength{\tabcolsep}{5pt}
\begin{tabular}{@{}lrr@{}}
\toprule
 & Build & Random builds \\
Method & budget & to match \\
\midrule
\textbf{Clew} & 10 & 72 \\
\textbf{Clew} & 20 & \textbf{169} \\
\addlinespace[2pt]
Model-guided search alone & 20 & 85 \\
Learned ranker & 20 & 83 \\
Learned ranker, 8 seeds & 20 & 75 \\
Global coreset & 20 & 70 \\
Learned ranker, 5-model ensemble & 20 & 60 \\
LightGBM & 20 & 53 \\
Additive ridge & 20 & 52 \\
Coreset prior & 20 & 50 \\
Nearest-neighbor prior, $k{=}8$ & 20 & 42 \\
Independent search alone & 20 & 33 \\
Nearest-neighbor prior, $k{=}1$ & 20 & 32 \\
TPE prior & 20 & 14 \\
20-flag configurations ranked by effects & 20 & 12 \\
\bottomrule
\end{tabular}
\par\smallskip
{\footnotesize On the 91 programs, the Clew rows average the random-search build counts needed to match each of the five runs. In Fig.~\ref{fig:results}(a), random search instead needs 156 builds to match Clew's five-run mean at 20 builds.\par}
\end{table}

\begin{table}[!htbp]
\centering
\caption{\textbf{Autotuners searching within the benchmark's configurations.} The best autotuner reaches a size reduction of 5.08\% at 20 builds, less than the reduction from Clew's list.}
\label{tab:a3b-pooltuners}
\footnotesize
\setlength{\tabcolsep}{5pt}
\begin{tabular}{@{}lrr@{}}
\toprule
 & \multicolumn{2}{c}{Size reduction over \Oz{} (\%) $\uparrow$} \\
\cmidrule(l){2-3}
Method & 10 builds & 20 builds \\
\midrule
\textbf{Clew} & \textbf{5.61} & \textbf{6.25} \\
\addlinespace[2pt]
SMAC3 & 3.55 & 4.81 \\
TPE autotuner & 3.85 & 4.84 \\
Genetic algorithm & 3.70 & 4.64 \\
Warm start from the model ensemble & 4.34 & 5.08 \\
Warm start from the coreset & 4.13 & 4.83 \\
\bottomrule
\end{tabular}
\par\smallskip
{\footnotesize 91 programs. Autotuner values are means over 10 seeds.\par}
\end{table}

\begin{table}[!htbp]
\centering
\caption{\textbf{Earlier autotuner runs not restricted to our benchmark's configurations.} At 20 builds, Clew is ahead of each autotuner on the programs that autotuner ran on.}
\label{tab:a3c-earlytuners}
\footnotesize
\setlength{\tabcolsep}{5pt}
\begin{tabular}{@{}lcr@{}}
\toprule
 & Clew $-$ autotuner, & \\
Autotuner & 20 builds (points) & Programs \\
\midrule
SMAC3 & 0.91 [0.61, 1.22] & 69 \\
OpenTuner & 0.48 [0.10, 0.83] & 69 \\
BOCS & 0.51 [0.15, 0.84] & 56 \\
\bottomrule
\end{tabular}
\par\smallskip
{\footnotesize Brackets indicate 95\% bootstrap intervals.\par}
\end{table}

\textbf{Autotuners and random search.}\phantomsection\label{sec:app-tuners}
Random search requires more builds to match Clew's list at 20 builds than to match any other method in the comparison (Table~\ref{tab:a3a-match}).
In addition, we compare Clew with two other sets of autotuner runs.
In the first, the autotuners are restricted, like random search, to the 2,000 measured configurations of a program (Table~\ref{tab:a3b-pooltuners}).
The second consists of earlier runs of three autotuners without this restriction, each compared on the programs it was applied to (Table~\ref{tab:a3c-earlytuners}).
Clew's list achieves a larger reduction at 20 builds in both.
The break-even number of programs in Table~\ref{tab:cost} is the total training cost, 33,648~s, divided by the build time saved per program relative to random search.
When each run of Clew is matched separately, random search requires 169 builds on average, which is $169-20=149$ more than Clew, and at 60~s per build the break-even is approximately four programs.

\FloatBarrier
\section{Why Clew Works}\label{sec:app-mechanism}
\begin{table}[!htbp]
\centering
\caption{\textbf{With the additive model fixed, the set of ranked configurations and exact minimization both shrink the first build.} On average, the top pick among sampled configurations produces larger code than \Oz{}, and the top pick among 20-flag configurations produces smaller code. Learned rankers on the sampled configurations and a search over all configurations still produce larger code than \Oz{}.}
\label{tab:a7-selection}
\footnotesize
\setlength{\tabcolsep}{4pt}
\begin{tabular}{@{}lrr@{}}
\toprule
 & Flags & First-build size \\
Configurations ranked & changed & reduction (\%) $\uparrow$ \\
\midrule
\multicolumn{3}{@{}l}{\textit{(a) Additive model $\tilde{\mathbf{a}}^{\top}\mathbf{x}$ of Equation~\eqref{eq:combined}}} \\
2,000 sampled configurations ($S_p$) & 48.9 (41--58) & $-$0.45 \\
20,000 random 20-flag configurations & 20 & 0.47 \\
All $2^{115}$ configurations (sign rule) & 20.4 (10--34) & \textbf{1.03} \\
\addlinespace[2pt]
\multicolumn{3}{@{}l}{\textit{(b) Learned rankers, own predictions}} \\
Learned ranker & & \\
\quad all 2,000 sampled & 54.9 & $-$2.33 \\
\quad 100 sampled with fewest changes & 46.4 & $-$1.08 \\
Learned ranker, 5-model ensemble & & \\
\quad all 2,000 sampled & 54.7 & $-$0.81 \\
\quad 100 sampled with fewest changes & 46.4 & $-$1.51 \\
\addlinespace[2pt]
\multicolumn{3}{@{}l}{\textit{(c) Independent search, one cost model}} \\
Any number of changed flags & 23.6 (13--32) & $-$1.08 \\
\bottomrule
\end{tabular}
\par\smallskip
{\footnotesize 91 programs, mean of five runs (one run for the 5-model ensemble and for block (c)). Parentheses show ranges over programs and runs. The 20-flag configurations correspond to the Clew variant ``20-flag configurations ranked by effects'' in Table~\ref{tab:ablations}. Rows with 100 configurations use those of each program that change the fewest flags.\par}
\end{table}

\phantomsection\label{sec:app-selection}%
The comparison of the sign rule (Section~\ref{sec:signrule}) with the top pick combines two differences, the use of the cost model and the set of configurations available for selection.
To separate them, block (a) of Table~\ref{tab:a7-selection} keeps the additive model fixed and varies only the set, in which case the top pick is the configuration with the smallest sum of combined effects $\tilde{\mathbf{a}}^{\top}\mathbf{x}$.
Selected from the sampled configurations $S_p$, the top pick yields code that is on average 0.45\% larger than with \Oz{} and changes 48.9 flags on average, more than twice the number in the first configuration.
We then select from 20,000 random configurations with exactly 20 changed flags, a number close to that of the first configuration.
This set, used by the variant ``20-flag configurations ranked by effects'' of Table~\ref{tab:ablations}, yields a mean reduction of 0.47\%.
The sign rule, finally, minimizes the additive model exactly over all $2^{115}$ configurations and achieves a mean reduction of 1.03\%.
The mean increase thus becomes a mean reduction when only the set is changed.

One reason for the increase on $S_p$ is the construction of the sample.
Each flag is changed independently with probability 0.5, so the number $X$ of changed flags follows a binomial distribution, and
\begin{equation}
P(X \le 20) \;=\; 2^{-115}\sum_{i=0}^{20}\binom{115}{i} \;\approx\; 3.53\times10^{-13}.
\label{eq:binomtail}
\end{equation}
The learned rankers score only sampled configurations, and their top picks therefore almost never come as close to \Oz{}, in the number of changed flags, as the first configuration of Clew.
To reduce this distance, block (b) of Table~\ref{tab:a7-selection} restricts the selection to the 100 sampled configurations of each program with the fewest changes.
Even with this restriction, the top picks change approximately 46 flags, compared to approximately 20 in the first configuration of Clew, and both the learned ranker and its 5-model ensemble increase first-build code size on average.

Block (c) therefore removes the sample.
It uses the independent search of Section~\ref{sec:search} with one cost model and without the limit on the number of changed flags.
The best configuration of this search changes 23.6 flags on average, close to the 20.4 of the first configuration, but its code is 1.08\% larger than with \Oz{}.
A low number of changed flags is therefore not sufficient when complete configurations are selected by their predicted size.

\FloatBarrier
\section{Code Size and Runtime on NPB}\label{sec:app-npb}
\begin{table}[!htbp]
\centering
\caption{\textbf{NPB code size and runtime by size weight.} Selecting by size alone produces the smallest code, which runs 1.110 times as long as \Oz{}.}
\label{tab:a9-npbtradeoff}
\footnotesize
\setlength{\tabcolsep}{5pt}
\begin{tabular}{@{}lrr@{}}
\toprule
 & Size reduction & Runtime \\
Size weight $\theta$ & over \Oz{} (\%) $\uparrow$ & vs \Oz{} ($\times$) $\downarrow$ \\
\midrule
0 (runtime only) & $-$0.68 & 0.981 \\
0.25 (runtime-weighted) & 0.74 & 0.984 \\
0.5 & 2.03 & 0.998 \\
1 (size only) & 5.62 & 1.110 \\
\bottomrule
\end{tabular}
\par\smallskip
{\footnotesize Seven held-out NPB programs, 20 builds, geometric means. The row for $\theta = 0.25$ is the runtime-weighted pick of Table~\ref{tab:npb}(b).\par}
\end{table}

For each program, the developer can select \Oz{} or any of the 20 builds of the list, and once runtime is measured, this selection can weigh code size against runtime.
Let $r$ and $t$ be the size and runtime ratios of a build to \Oz{}, and let $r^{*}$ and $t^{*}$ be the smallest value of each ratio among the builds of the list and \Oz{}.
With a size weight $\theta$ between 0 and 1, we select the build that minimizes $\max\{\theta(r-r^{*}),(1-\theta)(t-t^{*})\}$, the larger of the two weighted differences.
Table~\ref{tab:a9-npbtradeoff} reports the results for each size weight evaluated.
The runtime-weighted pick of Table~\ref{tab:npb}(b) uses $\theta=0.25$, which weights runtime three times as heavily as size.

For \Othree{} and the first build, Table~\ref{tab:npb}(b) reports median runtimes over 20 repetitions.
For the selection, we measure the runtime of each build in ten repetitions, running the binaries of a program in turn with 18 threads each.
Selection and estimation use different measurements.
In each of 200 random splits, five repetitions are used to select the build and the remaining five to estimate its runtime, so that the selected build receives no credit for timing noise, and the results are averaged over the splits.
The runtime ratio is the median runtime of the build divided by the median runtime of \Oz{}, computed within each group of repetitions.

Selecting by size alone yields the smallest code size, below that of \Oz{}, but at 1.110 times the runtime of \Oz{} (Table~\ref{tab:a9-npbtradeoff}).
When only runtime is considered, the selected builds have a lower runtime than \Oz{}, with an increase in code size of 0.68\%.
The runtime-weighted pick lies between the two and reduces both code size and runtime relative to \Oz{}.

\end{document}